\documentclass[%
 reprint,
 onecolumn,
 10pt,
 amsmath,amssymb,
 prfluids,
 superscriptaddress
]{revtex4-2}

\usepackage{graphicx}
\usepackage{dcolumn}
\usepackage{bm}
\usepackage{xcolor}
\usepackage[colorlinks=true, allcolors=blue]{hyperref}
\usepackage[normalem]{ulem}
\usepackage{import}      % provides \import, \subimport
\usepackage{graphicx}    % \includegraphics, used inside the .pdf_tex
\usepackage{xcolor}      % Inkscape exports color definitions
\usepackage{transparent} % only if your drawing uses transparency
\newcommand{\St}{\mathrm{St}}

\begin{document}

\preprint{APS/123-QED}

\title{Turbulent separation bubble: Linking low-frequency dynamics, bistability and mean flow deformation using tri-global stability analysis}

\author{Lukas M.\ Fuchs}
\email{l.fuchs@tu-berlin.de}
\affiliation{Laboratory for Flow Instabilities and Dynamics, Technical University Berlin, Berlin, Germany}
\author{Sophie J.\ Knechtel}
\affiliation{Laboratory for Flow Instabilities and Dynamics, Technical University Berlin, Berlin, Germany}
\author{Kilian Oberleithner}
\affiliation{Institute of Fluid Mechanics and Heat Transfer, Johannes Kepler University Linz, Linz, Austria}
\author{Jakob G.R.\ von Saldern}
\affiliation{Laboratory for Flow Instabilities and Dynamics, Technical University Berlin, Berlin, Germany}
\date{\today}

\begin{abstract}
In this study, we intend to link two seemingly distinct interpretations of low-frequency breathing in turbulent separation bubbles: the stochastically forced response of a weakly damped global mode and intermittent switching between two states arising from an unstable global mode. We consider a turbulent separation bubble forming over a backward-facing ramp in a spanwise-confined channel, for which both interpretations are supported by experimental observations. Tri-global stability and resolvent analyses are performed on a spanwise-homogeneous Reynolds-averaged Navier--Stokes base flow and on three-dimensional base flows obtained by superposing the leading stationary eigenmode at finite amplitudes. The leading global modes reproduce the spatial structure of the experimentally observed low-frequency dynamics, and a mesh convergence study suggests that the leading stationary mode is weakly unstable. Deforming the base flow along this mode in either direction reduces its growth rate toward marginal stability, provided that the associated redistribution of eddy viscosity is accounted for. The resulting finite-amplitude states resemble the experimentally observed bistable states, with one also reproducing the characteristic three-dimensional deformation of the measured mean separation bubble. Resolvent analysis recovers the measured low-frequency coherent structures when linearized about the spanwise-homogeneous base flow rather than the saturated states. These findings suggest that low-frequency breathing, bistability, and three-dimensional mean-flow deformation are governed by the same stationary global mode operating close to the stability threshold.
\end{abstract}

\maketitle
\section{Introduction}
\label{sec:intro}
% P1: Intro
When a fluid flows around a solid body, the resulting flow can be classified as either attached or separated. The flow is termed attached when it closely follows the contour of the body without the streamlines diverging from the surface. Flows around bodies and surfaces are ubiquitous in nature and engineering, and the occurrence of separation governs performance, drag, noise, and in extreme cases whether an aircraft flies or crashes. Understanding the details of flow separation and reattachment has therefore been a central research topic for decades. Of particular interest in recent years is the study of turbulent separation bubbles (TSBs), in which a turbulent flow detaches from a surface and reattaches further downstream, creating a region of recirculating flow which is called ``bubble''. Such flows exhibit fluctuations over a broad range of frequencies, which can pose significant problems in engineering applications.

% P2: configurations in which TSBs occur
Turbulent separation bubbles appear in a large number of geometries and flow configurations. They are either anchored at a sharp edge called geometry-induced or form under an adverse pressure gradient (APG), the latter is also termed smooth-body separation. Frequently studied configurations include the backward-facing ramp \citep{Kaltenbach1999StudySimulation, WeissAIAAJ2022}, the flat plate under an imposed APG \citep{Patrick1987_Nasa, NaMoin1998JFM, Wu2019, Cura2024, Cura2025, Abe2017, MohammedTaifur_Weiss_2016}, the smooth ramp \citep{Song2000, Simmons2024}, the Gaussian bump \citep{williams_Experimental_2020, gray_Experimental_2023, KlopschJFM2026, Manohar_GaussianBump_2026_JFM} and the BeVERLI Hill \citep{Ozoroski2022, Gargiulo2022}. On airfoils, TSBs occur near the trailing edge \citep{ZamanMcKinizieRumsey1989JfM, WandGhaemi2022_JfM} and can organize into spanwise cellular patterns known as stall cells \citep{WinkelmannBarlow1980_stallCells, SarrasJfM2024}. At transonic speeds, separation at the foot of an oscillating shock gives rise to buffet \citep{Crouch2009, Paladini2019, Plante2020SimilaritiesStall, Plante2020LinkDynamics, Timme_JFM_2020, Houtman_2023_triglobalRA}, and at higher Mach numbers, shock-induced separation is studied as shock-wave/boundary-layer interaction (SBLI) \citep{Delery1985_shock, DussaugeDupontDebieve2006, PoggieAIAA2015, Hao2023, Bugeat2022JfM, Wang2015, Sidharth2018, Hildebrand2018}.

% P3: breathing is introduced 
Turbulent separation bubble flows are known to feature very low frequency dynamics. As early as 1982, \citet{EatonJohnston1982} pointed to a motion that carries a substantial part of the fluctuation energy and evolves an order of magnitude more slowly than the shedding and the Kelvin--Helmholtz instability of the shear layer. The phenomenon has been studied extensively in the past decades and is commonly known as separation bubble breathing. This is a modulation of both separation and reattachment points that describes a slow enlargement and shrinking of the separation region and has been observed at around $\St\lesssim 0.01$ \citep{Weiss2015UnsteadyBubble, MohammedTaifur_Weiss_2016, Borgmann2024}. The Strouhal number $\St = f L_b / u_{\infty}$ for TSBs is commonly defined with the frequency $f$, the mean streamwise bubble length $L_b$ and the free-stream velocity $u_{\infty}$ which goes back to \citet*{Mabey1972}.

% P4: stationary 3D mode, reverse-flow threshold, stable or unstable
In recent years, the low-frequency breathing motion has been associated with a stationary, three-dimensional eigenmode from a linear stability analysis (LSA). A mode is referred to as stationary when its eigenvalue has zero frequency, so that the mode does not oscillate in time but only grows or decays. Such modes have been reported for laminar separation bubbles \citep{Theofilis2000, Rodrguez2010, Rodrguez2013, Gallaire2007, Marquet2009DirectNon}, transitional separation bubbles \citep{SavarinoJFM2025}, turbulent separation bubbles \citep{Cura2024, Cura2025, SarrasJfM2024, FuchsJFM2026}, as well as for laminar oblique \citep{Bugeat2022JfM} and turbulent \citep{Hao2023} SBLIs. In laminar separation bubbles, this mode drives the three-dimensionalization of an otherwise two-dimensional bubble \citep{Theofilis2000} and becomes unstable once the reverse flow exceeds about $7.5\%$ of the free-stream velocity \citep{Rodrguez2010}. A similar reverse-flow threshold has been reported for transitional separation bubbles \citep{SavarinoJFM2025} and for laminar separation ahead of axisymmetric compression corners \citep{Scholten2026}. For turbulent flows, the stationary mode has been reported as weakly damped \citep{Cura2024} but also as unstable \citep{Hao2023, Cura2025}. In our previous bi-global analysis of a TSB \citep{FuchsJFM2026}, as well as in Refs.~\cite{SarrasJfM2024, Klopsch2026_TSFP}, the stability of the stationary mode was found to depend on how turbulence is accounted for in the linear stability analysis. 

% P5: low-pass filter idea and how a stationary eigenmode is connected to it
In many experimental studies, the breathing dynamics appear as a low-pass filter in wall-pressure and velocity spectra, with little frequency selectivity below a cutoff frequency and a rapid decay above it. This has been reported for SBLIs \citep{Plotkin1975, PoggieAIAA2015} and low-speed TSBs \citep{MohammedTaifur_Weiss_2016, MohammedTaifourJfM2021, Cura2024}. \citet{Bugeat2022JfM} and \citet{SarrasPhD_thesis} showed that a weakly damped stationary eigenmode creates a low-pass filter response in the forced dynamics, with its growth rate setting the cutoff frequency. 
Some studies, however, describe the low-frequency dynamics in the time domain as irregular and intermittent rather than harmonic broadband modulation. In Ref.~\cite{Steinfurth_XLASER_2022}, the bubble size changes intermittently between enlarged and contracted states, and the residence times in these states vary strongly. Asymmetric, nonperiodic states in nominally symmetric geometries have been reported for bluff bodies such as the Ahmed body \citep{Grandemange2012, Grandemange2013} and for several hill and bump flows, including the Simpson bump, the NASA hump, the FAITH hill, the Eaton bump, the Boeing speed bump, and the BeVERLI hill, as reviewed by \citet{WilliamsSmits_asymmetry_review_2025}. Over a Boeing Gaussian bump, \citet{Manohar_GaussianBump_2026_JFM} recently identified two separate processes from wall-pressure measurements and particle image velocimetry (PIV): A symmetric breathing-type motion stretches and contracts the separated region in the streamwise direction, while the separation zone slowly meanders antisymmetrically across the span, which they associate with bistable switching in other configurations. \citet{Steacy_GaussianBump_2026_TSFP} observed both motions and varied the spanwise confinement. With increasing confinement, the low-frequency component was amplified and developed into bimodal switching between antisymmetric states. For the backward-facing ramp configuration considered in the present work, \citet{SteinfurthPRF2026} recently found intermittent bistable dynamics in time-resolved PIV data. Unlike over the Gaussian bump, the two states in the backward-facing ramp case are symmetric about the centerline, with the bubble either enlarged or contracted along the centerline.

% P7: central research question
As described above, the breathing dynamics can be interpreted in two ways. In the first, a weakly damped stationary mode causes a low-pass filter behavior in the forced dynamics \citep{Bugeat2022JfM,SarrasPhD_thesis,FuchsJFM2026}, which reproduces results from data-driven analyses that assume the turbulent statistics to be stationary, as it is assumed in a Fourier-based analysis such as spectral proper orthogonal decomposition (SPOD). The second is a statistical description of the data as intermittent and aperiodic switching between two states, which is connected to bistability \citep{SteinfurthPRF2026}. The present work aims to bridge the gap between these two ways to model low-frequency breathing in turbulent separation bubbles.

% P8: Summary of our JFM and Bens PRF
In our previous study \citep{FuchsJFM2026}, we investigated a TSB forming over a backward-facing ramp in a channel confined by sidewalls. SPOD of time-resolved PIV data revealed low-frequency structures that form standing waves across the span. The bi-global stability analysis identified a stationary eigenmode as the origin of these structures and attributed it to a centrifugal mechanism, with lift-up possibly contributing to the downstream streaks. When using the eddy viscosity of the underlying Reynolds-averaged Navier--Stokes (RANS) simulation to account for turbulent effects in the resolvent analysis, this mode was unstable. Since resolvent analysis requires a stable spectrum, we multiplied the eddy viscosity by a factor that shifted the spectrum toward lower growth rates and chose this factor to match the resolvent gain and the low-pass filter behavior observed in the SPOD. Because the bi-global operator does not include the sidewalls, two resolvent modes with opposite spanwise wavenumbers had to be superposed to model the standing waves. In summary, the unscaled operator yielded an unstable stationary mode, whereas the stabilized operator combined with this standing-wave model reproduced the spanwise structure of the measured SPOD modes very well. The same flow configuration was recently analyzed by \citet{SteinfurthPRF2026}. They conducted a proper orthogonal decomposition (POD) of full-span PIV snapshots, showed that the leading POD mode has opposite sign along the centerline and near the sidewalls, and modeled the amplitude of this mode by a nonlinear Langevin equation. The identified drift combines a positive linear growth rate with a cubic saturation term. As a result, the state of zero amplitude is unstable, and two equilibria with nonzero amplitudes of opposite sign exist. The potential barrier between these equilibria is small compared with the noise intensity, so turbulent forcing drives frequent switching between them and the amplitude distribution is bimodal. The dominant low-frequency structure therefore indicates bistable switching between two three-dimensional states. In addition, a three-dimensional (3D) mean flow reconstruction based on experimental data \citep{SteinfurthPINN_PoF2024} shows a bubble that is short along the centerline and larger near the sidewalls, a deformation that is often attributed to corner flows \citep{SteinfurthPINN_PoF2024, MohammedTaifourJfM2021}.

% P9: Second research question
As discussed above, low-frequency breathing of turbulent separation bubbles has, to the best of our knowledge, so far been explained within global linear modeling frameworks exclusively as the forced response of a weakly damped, zero-frequency global mode. In the present study, we build on reported observations of bistability and investigate whether this breathing can also be modeled as bistable dynamics arising from an unstable global mode. This interpretation is consistent with both data-driven observations in the literature and previous modeling results demonstrating a strong sensitivity of the modal growth rate to turbulence modeling, with the predicted stability of the mode largely determined by the modeling choices.

To test this interpretation, we perform a tri-global stability analysis of the mean flow in the backward-facing ramp configuration \citep{SteinfurthPINN_PoF2024, FuchsJFM2026, Steinfurth_TSFP_204}. We initially consider the two-dimensional mean flow obtained from a RANS simulation \citep{FuchsJFM2026} that approximates the PIV data. We extrude this two-dimensional flow along the span to obtain a spanwise-homogeneous base flow and apply spanwise boundary conditions to validate the standing-wave model developed in our previous bi-global analysis \citep{FuchsJFM2026} and investigate the effect of the spanwise domain extent on the tri-global eigenmode. Subsequently, we examine the stability characteristics of deformed base flows obtained by superimposing the tri-global zero-frequency mode on the two-dimensional RANS mean flow. An energy-budget analysis of the tri-global mode provides a detailed assessment of the influence of turbulence-modeling choices.
We interpret the results in the context of the bistable dynamics reported in the literature and the characteristic three-dimensional mean-flow shape observed in the backward-facing ramp configuration. Finally, we apply resolvent analysis to the two-dimensional and deformed three-dimensional base flows and discuss how the interpretation of breathing as the forced response of a weakly damped global mode relates to bistability arising from an initially unstable mode.

% P11: how the paper is organized
The paper is organized as follows. Section~\ref{sec:problem} describes the experiment, the base flows and the formulation of the stability and energy budget analyses. Section~\ref{sec:results} presents the tri-global analyses on the spanwise-homogeneous base flow, the comparison with the 3D mean flow and the analyses on the deformed base flow. Section~\ref{sec:discussion} discusses the results, and Sec.~\ref{sec:conclusion} concludes the main findings.

\section{Problem formulation and methods}\label{sec:problem} 

This section first introduces the flow configuration and the experimental data, including the three-dimensional mean flow and the SPOD modes. It then describes how the two- and three-dimensional base flows are obtained and presents the governing equations of the linear stability, followed by the formulation of the energy budget and the numerical setup.

\subsection{Experiment, three-dimensional mean flow and SPOD}
\label{sec:experiment}

\begin{figure}[b]
\centering
\def\svgwidth{0.99\columnwidth}
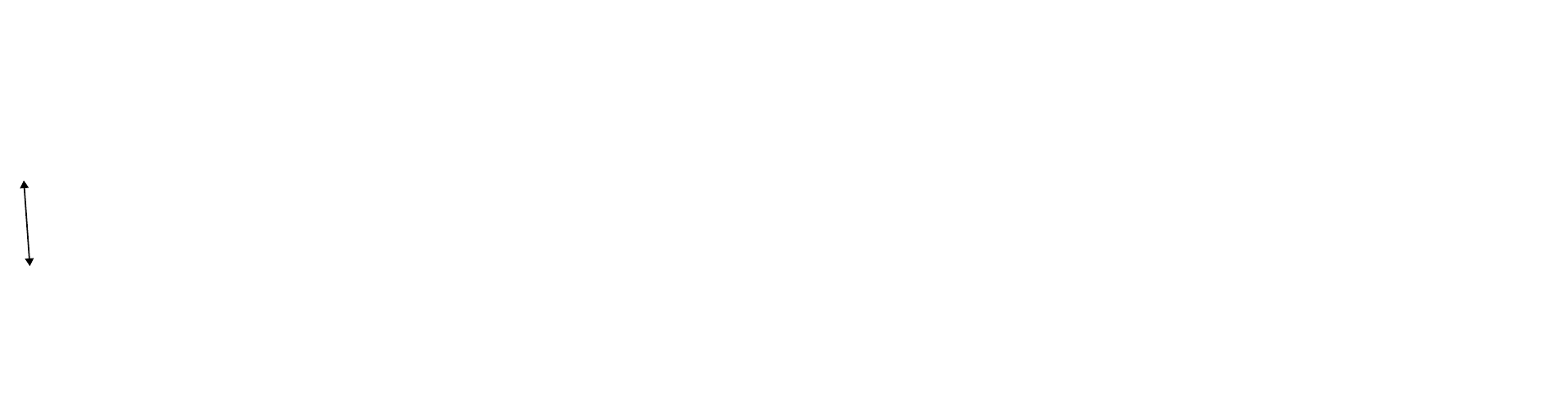
\caption{Flow configuration. (a) Geometry of the test section. (b) Coordinate system and PIV planes with exemplary snapshots. (c) Three-dimensional mean-field reconstruction published by \citet{SteinfurthPINN_PoF2024}, with the reverse-flow region indicated by the $\bar{u}=0$ isosurface.}
\label{fig:setup}
\end{figure}

The analyzed configuration is shown in Fig.~\ref{fig:setup}(a). A straight channel of height $h=0.4\,\mathrm{m}$ and spanwise width $L_z=0.6\,\mathrm{m}$ is followed by a ramp on the bottom wall that is inclined by $\varphi=20^\circ$ and has an axial extent of $L_r=0.32\,\mathrm{m}$. Separation is induced by the adverse pressure gradient that results from the widening of the cross-section, and the separated shear layer reattaches on the horizontal plate downstream of the ramp. The free-stream velocity is $u_\infty=20\,\mathrm{m/s}$ and the Reynolds number based on the momentum thickness $\vartheta \approx 0.7\,\mathrm{mm}$, measured at $x=-0.2\,\mathrm{m}$, is $Re_\vartheta \approx 1000$. On the centerline, the mean bubble extends over $L_b \approx 0.2\,\mathrm{m}$. This length is used to define the Strouhal number $\St = f L_b / u_\infty$ %and the non-dimensional spanwise wavenumber $\beta L_b / 2\pi$.
and serves as the reference length for the spatial coordinates. Time-resolved PIV was conducted in the symmetry ($xy$) plane, covering the entire separation and reattachment region, and in a horizontal ($xz$) plane located $0.045\,\mathrm{m}$ above the bottom wall, covering the full width between the sidewalls. The measurement planes and exemplary snapshots are indicated in Fig.~\ref{fig:setup}(b).
The same configuration was used by \citet{SteinfurthPINN_PoF2024} to reconstruct the full three-dimensional mean field from wall-pressure, wall-shear-stress and PIV data by means of a physics-informed neural network (PINN). The network maps spatial coordinates onto the mean-field quantities and is trained by minimizing both the discrepancy with the measurements and the residual of the governing RANS equations. This method can be used to create smooth, differentiable and finely resolved fields that are based on sparse data from different sources. This approach has been successfully applied to turbulent flows in recent years \citep{Raissi_PINN_2018, vonSaldern_PoF_2022, KlopschJFM2026}. The reconstruction is displayed in Fig.~\ref{fig:setup}(c), where the reverse-flow region is marked by the $\bar{u}=0$ isosurface. The mean flow is clearly inhomogeneous in the spanwise direction: separation sets in further upstream near the sidewalls, so that the bubble is larger close to the walls and thinner along the centerline, and the mean separation line adopts a U-shape. Such enlarged regions of reverse flow near the sidewalls are often attributed to corner-flow effects \citep{SteinfurthPINN_PoF2024, MohammedTaifourJfM2021}. Whether the spanwise inhomogeneity of the mean field is also influenced by a stationary mode is one of the questions addressed in this work.

\begin{figure}[b]
\def\svgwidth{0.65\columnwidth}
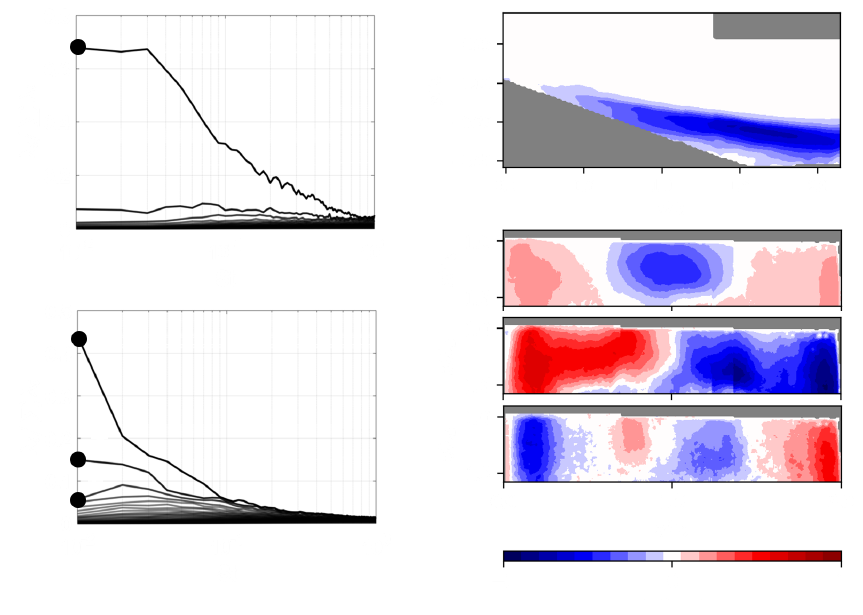
\caption{\label{fig:SPOD} Energy share of the SPOD modes of (a) symmetry-plane PIV dataset and (b) horizontal-plane PIV dataset. (c) Leading SPOD mode in the symmetry plane and (d)--(f) leading, subleading and third modes in the horizontal plane at $\St=0.01$. Figure adapted from \citet{FuchsJFM2026}.}
\end{figure}

The low-frequency dynamics in both PIV planes were analyzed in \citet{FuchsJFM2026} by means of SPOD, and the resulting spectra and modes are reproduced in Fig.~\ref{fig:SPOD}. In the symmetry plane, the low-frequency range below $\St = 0.05$ is dominated by a single mode that spans the entire bubble and forms a streamwise-elongated structure. In the horizontal plane, there are three relevant modes with decreasing energy content at $\St \approx 0.01$. Their real and imaginary parts differ only by a reversal of sign and not by a spanwise phase shift, which identifies them as standing waves rather than traveling waves, because the nodes keep their spanwise position. The leading mode has two nodes, the subleading mode has a single node on the centerline, and the third mode has three nodes. A node describes a position where the mode magnitude is always approximately zero. An antinode is a position of maximum magnitude. In all three cases, the antinodes are located close to the sidewalls.

\subsection{Two- and three-dimensional base flows}
\label{sec:base_flows}

To investigate the low-frequency breathing motion, this study employs linear stability and resolvent analysis, both of which require a base flow of the full domain, which is not provided by the experiments. This section describes how the two-dimensional base flow of the bi-global analysis is obtained and how it is extended to the three-dimensional base flows used in the tri-global analyses. 

\subsubsection{Two-dimensional base flow}\label{sec:base_flow_2D} 
\begin{figure}[btb]
\centering
\def\svgwidth{0.98\columnwidth}
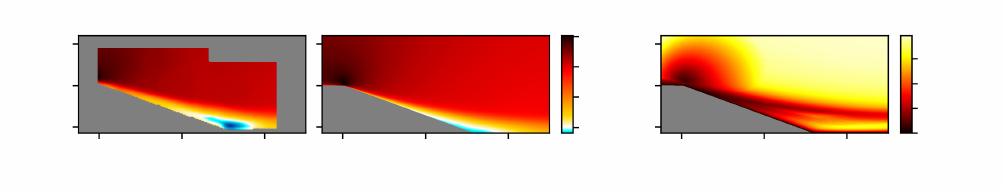
\caption{Mean streamwise velocity in the symmetry plane obtained from PIV (a) and from the RANS simulation (b), together with the RANS eddy-viscosity field (c).}
\label{fig:PIV_RANS}
\end{figure}

Since the low-frequency structures are strongly elongated in the streamwise direction, the base flow has to extend well beyond the PIV domain \citep{FuchsJFM2026}. A two-dimensional RANS simulation with the $k$-$\omega$-SST turbulence model \citep{kOmegaSST_baseModel, kOmegaSST_updated} was therefore performed in \citet{FuchsJFM2026}, with the inlet turbulence intensity tuned such that the computed bubble size approximately matches the measured one. This approach also provides the eddy-viscosity field required for the linear operator. Figure~\ref{fig:PIV_RANS} compares the PIV mean field $\bar{u}_\mathrm{PIV}$ with the RANS mean field $\bar{u}$ and shows the eddy viscosity $\bar{\nu_t}$. The topologies agree well, although the measured bubble shows somewhat stronger reverse flow. Further details on the simulation are given in \citet{FuchsJFM2026}.

\subsubsection{Spanwise-homogeneous three-dimensional base flow}
\label{sec:base_flow_3D_spanwise_homogeneous}
Extruding the two-dimensional RANS solution and its eddy viscosity field along the span gives a three-dimensional, spanwise-homogeneous base flow of width $L_z=0.6\,\mathrm{m}$, matching the experimental domain. Two points motivate this choice. First, the two-dimensional simulation suppresses three-dimensional perturbations by construction, so the mean flow contains none of the three-dimensional features seen in the measured field in Fig.~\ref{fig:setup}(c). On a spanwise infinite domain, a tri-global analysis of this extruded base flow would yield the same results as the bi-global analysis of the two-dimensional base flow. The only difference in the present setup is the spanwise confinement by the sidewalls, which allows us to isolate their influence on the eigenmodes. Second, deforming the mean flow along the span is precisely the effect expected from an unstable stationary mode, so a base flow that already carries such a deformation would obscure whether the mode causes it. Prescribing a spanwise-homogeneous state keeps this question open and, at the same time, keeps the tri-global results directly comparable to the standing-wave model of \citet{FuchsJFM2026}, which rests on the same base flow.

\subsubsection{Deformed three-dimensional base flow}
\label{sec:base_flow_3D}
In this section, we construct a deformed base flow by adding the scaled stationary eigenmode to the spanwise-homogeneous base flow. Several indicators suggest that the stationary eigenmode is weakly unstable. Our previous work \citep{FuchsJFM2026} and other studies \citep{SarrasJfM2024, Klopsch2026_TSFP} showed that its growth rate depends on how turbulence is accounted for. In addition, the Langevin model of \citet{SteinfurthPRF2026} identifies an unstable state, and the mesh study in Sec.~\ref{sec:mesh_Independence_and_growth_rate} points in the same direction. Such a mode would deform the spanwise-homogeneous base flow along the span until nonlinear effects limit its amplitude. The deformed base flow is used to examine how this deformation acts on the stability of the mode, whether it can limit the growth at a finite amplitude, and how the deformed state compares with the 3D mean flow.

%% NEW
The deformed base flow is given by
\begin{equation}
\bar{\bm{u}}_{\alpha}(x,y,z) = \bar{\bm{u}}(x,y) + \alpha\, u_\infty \frac{\operatorname{Re}(\hat{\bm{u}}(x,y,z))}{|\operatorname{Re}(\hat{\bm{u}})|_{\max}}, \label{eq:3D_mean}
\end{equation}
where $\bar{\bm{u}}(x,y)=[\bar{u},\bar{v},0]^T$ contains the velocity components of the spanwise-homogeneous base flow from the two-dimensional RANS, which has zero spanwise velocity. It is superposed with the real part of the leading stationary tri-global eigenmode of this base flow, where $\hat{\bm{u}}(x,y,z)=[\hat{u},\hat{v},\hat{w}]^T$ denotes its velocity components. The real part of the mode is normalized by $|\operatorname{Re}(\hat{\bm{u}})|_{\max}$, the largest absolute value of $\operatorname{Re}(\hat{u})$, $\operatorname{Re}(\hat{v})$ and $\operatorname{Re}(\hat{w})$ in the domain, and scaled by the free-stream velocity $u_\infty$. The scalar parameter $\alpha$ controls the degree of base flow deformation, and $\alpha=0$ recovers the spanwise-homogeneous base flow.

The RANS solution provides the pressure $\bar{p}$ and the eddy viscosity $\nu_t$ in addition to the velocity $\bar{\bm{u}}$. In our disturbance equations, we do not account for perturbations of the eddy viscosity, so the eigenmode contains only velocity and pressure components. The base flow pressure $\bar{p}$ does not enter the linear operator, Eq.~(\ref{eq:coherent_full}) in Sec.~\ref{sec:linear_framework}, and its deformation is therefore not considered.

To also account for three-dimensional turbulence effects, we approximate a 3D eddy viscosity of the deformed base flow from its velocity field with a Prandtl mixing-length model, given by
\begin{equation}
\nu_{t,3D}(x,y,z)=  l_m^2(x,y)  \bigg | \frac{\partial \bar{u}_\alpha(x,y,z)}{\partial y}  \bigg |,
\end{equation}
which relates the eddy viscosity to the local shear rate of the $u$-component of the deformed base flow and an estimated turbulent mixing length $l_m$. The squared mixing length is derived from the eddy viscosity of the two-dimensional (2D) RANS solution, given by
\begin{equation}
l_m^2(x,y) = \frac{\nu_t(x,y)}{\big| \frac{\partial \bar{u}(x,y)}{\partial y} \big|} , \label{eq:mixing_length}
\end{equation}
using the eddy viscosity $\nu_t(x,y)$ from the RANS that was modeled using $k$-$\omega$-SST. In this way, the eddy viscosity follows the spanwise deformation of the base flow, while the mixing length is kept fixed at its two-dimensional distribution. The resulting mixing-length distribution is shown in Fig.~\ref{fig:mixing_length} in Appendix~\ref{sec:appendix_mixing_length}. In Sec.~\ref{sec:alpha_study}, we perform linear stability analysis of the velocity field of deformed base flows (using different amplitudes $\alpha$) with both the two-dimensional eddy viscosity $\nu_t(x,y)$ and the three-dimensional field $\nu_{t,3D}(x,y,z)$ to assess the influence of the turbulence modeling. Throughout the paper, the two fields are referred to as 2D~$\nu_t$ and 3D~$\nu_t$.
%%%%%%%%%%%%%%%%%%%%%%%%%%%%%%%%%%%%%%%%%%%
% KILIANS NEW LSA SECTION 08.12.2026
%%%%%%%%%%%%%%%%%%%%%%%%%%%%%%%%%%%%%%%%%%%
\subsection{Linear stability analysis}
\label{sec:linear_framework}

The linear stability analysis is based on the unsteady 
incompressible RANS equations with a Boussinesq eddy viscosity closure. 
Compressibility is neglected since the Mach number remains 
below $0.1$. The velocity $\bm{u}$, modified pressure $p$ 
and eddy viscosity $\nu_t$ are decomposed into a steady 
base state and time-dependent 
perturbations,
$\bm{u}=\bar{\bm{u}}+\bm{u}'$,
$p=\bar{p}+p'$ and
$\nu_t=\bar{\nu}_t+\nu_t'$.
Linearization about the base state yields the perturbation 
equations
\begin{equation}
\frac{\partial \bm{u}'}{\partial t}
= -(\bar{\bm{u}}\bm{\cdot}\bm{\nabla})\bm{u}'
  -(\bm{u}'\bm{\cdot}\bm{\nabla})\bar{\bm{u}}
  -\frac{1}{\rho}\bm{\nabla}p'
  +\bm{\nabla}\bm{\cdot}
  \Bigl[(\nu+\bar{\nu}_t)
  [\bm{\nabla}+\bm{\nabla}^T]\bm{u}'\Bigr]
  -s(\bm{x})\bm{u}',
\qquad
\bm{\nabla}\bm{\cdot}\bm{u}'=0,
\label{eq:coherent_full}
\end{equation}
where $\rho$ and $\nu$ denote the density and kinematic 
viscosity, respectively. A frozen eddy viscosity is assumed ($\nu_t'=0$), thereby avoiding the linearization of 
the turbulence closure \citep{SarrasJfM2024}. 
For notational simplicity, the overbar on the base flow 
eddy viscosity is omitted hereafter, reading $\nu_t \equiv \bar{\nu}_t$.
Retaining the base flow eddy viscosity in the linear operator 
has been shown to improve predictions of coherent structures 
in turbulent flows 
\citep{Symon2023UseFlow,vonSaldern_JFM_2024}.
The sponge term $-s(\bm{x})\bm{u}'$ is introduced to damp 
perturbations near the domain boundaries 
(see Sec.~\ref{sec:numerical_setup}).

For the two-dimensional base flow, the bi-global 
formulation employed in our previous study 
\citep{FuchsJFM2026} assumes harmonic perturbations in 
time and in the spanwise direction,
\begin{equation}
\bm{q}'(x,y,z,t)
=\hat{\bm{q}}(x,y)e^{i(\beta z-\lambda t)}
+\mathrm{c.c.},
\label{eq:ansatz_biglobal}
\end{equation}
where $\bm{q}'=[\bm{u}',p']^T$ and $\beta$ is the 
spanwise wavenumber. For the three-dimensional base flow, a tri-global formulation is employed and the perturbations are resolved in all three spatial 
directions,
\begin{equation}
\bm{q}'(x,y,z,t)
=\hat{\bm{q}}(x,y,z)e^{-i\lambda t}
+\mathrm{c.c.},
\label{eq:ansatz_LSA}
\end{equation}
allowing for spanwise confinement and spanwise-inhomogeneous 
base flows. In both formulations, $\lambda=\omega+i\sigma$ 
denotes the complex frequency, with angular frequency 
$\omega$ and temporal growth rate $\sigma$.

Substituting the tri-global ansatz 
[Eq.~\eqref{eq:ansatz_LSA}] into the perturbation equations 
[Eq.~\eqref{eq:coherent_full}] yields
\begin{equation}
-i\lambda\hat{\bm{u}}
= -(\bar{\bm{u}}\bm{\cdot}\bm{\nabla})\hat{\bm{u}}
  -(\hat{\bm{u}}\bm{\cdot}\bm{\nabla})\bar{\bm{u}}
  -\frac{1}{\rho}\bm{\nabla}\hat{p}
  +\bm{\nabla}\bm{\cdot}
  \Bigl[(\nu+\nu_t)
  [\bm{\nabla}+\bm{\nabla}^T]\hat{\bm{u}}\Bigr]
  -s(\bm{x})\hat{\bm{u}},
\qquad
\bm{\nabla}\bm{\cdot}\hat{\bm{u}}=0.
\label{eq:eigenvalue_problem}
\end{equation}
Discretizing the spatial operators yields the generalized 
eigenvalue problem
\begin{equation}
(\bm{A}-i\lambda\bm{B})\hat{\bm{q}}=0,
\label{eq:LSA_evp}
\end{equation}
where $\bm{A}$ represents the discretized spatial operator 
including the continuity constraint and $\bm{B}$ is the 
mass matrix. Eigenmodes with $\sigma>0$ are unstable, 
whereas those with $\sigma<0$ are stable.

The similarity between two modes is quantified by the 
alignment
\begin{equation}
A_{a,b}=
\frac{|\langle\hat{\bm{u}}_a,\hat{\bm{u}}_b\rangle|}
{\|\hat{\bm{u}}_a\|\,\|\hat{\bm{u}}_b\|},
\label{eq:alignment}
\end{equation}
evaluated after interpolating both velocity fields onto 
a common grid. An alignment of unity indicates identical 
mode shapes up to a complex scaling factor.

\subsection{Energy budget analysis\label{sec:energy_budget_method}}

To attribute the growth or decay of an eigenmode to individual physical mechanisms, Eq.~(\ref{eq:eigenvalue_problem}) is projected onto the eigenmode itself. 
This approach is inspired by the kinetic energy budget analysis of resolvent modes employed by \citet{Symon_2021_JFM} and \citet{Jin_Symon_2021_JFM}. %Within the resolvent framework, a direct connection to the turbulent kinetic energy equation can be established by deriving a kinetic energy budget for each individual resolvent mode. Provided that the resolvent operator exhibits low-rank behaviour, with a pronounced separation between the leading and suboptimal singular values, the turbulent kinetic energy budget can be approximated by the sum of the contributions from the dominant resolvent modes. This decomposition allows for the identification of energy sources and sinks associated with individual modes and their relation to non-modal energy transfer.
In the present work, this concept is adopted in the context of modal stability analysis. For the non-oscillatory eigenmodes considered here, i.e. modes with zero frequency, projecting the eigenvalue equation onto the eigenmode itself yields a budget for the modal growth rate. The resulting decomposition allows for the quantification of individual contributions to the growth rate and thus the identification of stabilizing and destabilizing physical mechanisms.

% Taking the inner product with $\bm{\Hat{u}}^H$, integrating over the domain $\Omega$ and multiplying by $i$ yields the mode's energy budget 

The energy budget is derived within the linearized RANS framework introduced in Sec.~\ref{sec:linear_framework}, starting from the governing equations for the perturbations in Eq.~(\ref{eq:coherent_full}) and employing the modal formulation given in Eq.~(\ref{eq:eigenvalue_problem}). Taking the inner product of the momentum equation in Eq.~(\ref{eq:eigenvalue_problem}) with the eigenmode, using its Hermitian transpose $\hat{\bm{u}}^H$, and integrating over the domain $\Omega$ yields

\begin{equation}
\begin{aligned}
-i\lambda
\int_{\Omega}
    \hat{\bm{u}}^H \hat{\bm{u}} \,
    \mathrm{d}\Omega
={}&
\underbrace{
    -\int_{\Omega}
    \hat{\bm{u}}^H
    (\bar{\bm{u}}\bm{\cdot}\bm{\nabla})
    \hat{\bm{u}} \,
    \mathrm{d}\Omega
}_{\text{Convection}}
\underbrace{
    -\int_{\Omega}
    \hat{\bm{u}}^H
    (\hat{\bm{u}}\bm{\cdot}\bm{\nabla})
    \bar{\bm{u}} \,
    \mathrm{d}\Omega
}_{\text{Production}}
\underbrace{
    -\frac{1}{\rho}
    \int_{\Omega}
    \hat{\bm{u}}^H
    \bm{\nabla}\hat{p} \,
    \mathrm{d}\Omega
}_{\text{Pressure}}
\\
&+\underbrace{
    \int_{\Omega}
    \hat{\bm{u}}^H
    \bm{\nabla}\bm{\cdot}
    \Bigl[
        (\nu+\nu_t)
        [\bm{\nabla}+\bm{\nabla}^T]
        \hat{\bm{u}}
    \Bigr] \,
    \mathrm{d}\Omega
}_{\text{Dissipation}}
\underbrace{
    -\int_{\Omega}
    s(\bm{x})\hat{\bm{u}}^H\hat{\bm{u}} \,
    \mathrm{d}\Omega
}_{\text{Sponge}},
\end{aligned}
\label{eq:projected_eigenvalue_problem}
\end{equation}

where $\lambda=\omega+i\sigma$ denotes the complex eigenvalue of the mode. Assuming that the eigenmode is normalized such that
$
    \int_{\Omega} \hat{\bm{u}}^H \hat{\bm{u}} \,
    \mathrm{d}\Omega = 1,
$
and that the associated frequency $\omega$ is zero, the energy budget for the non-oscillatory eigenmode is thus obtained as

\begin{equation}
\begin{aligned}
\sigma ={}&
% \underbrace{
%     -\operatorname{Re}\left(
%     \int_{\Omega}
%     \bm{\Hat{u}}^H
%     (\bar{\bm{u}}\bm{\cdot}\bm{\nabla})
%     \bm{\Hat{u}} \,
%     \mathrm{d}\Omega
%     \right)
% }_{\text{Convection}=0}
%
\underbrace{
    -\operatorname{Re}\left(
    \int_{\Omega}
    \hat{\bm{u}}^H
    (\hat{\bm{u}}\bm{\cdot}\bm{\nabla})
    \bar{\bm{u}} \,
    \mathrm{d}\Omega
    \right)
}_{\text{Production}}
%
% \underbrace{
%     -\operatorname{Re}\left(
%     \frac{1}{\bar{\rho}}
%     \int_{\Omega}
%     \bm{\Hat{u}}^H
%     \bm{\nabla}\hat{p} \,
%     \mathrm{d}\Omega
%     \right)
% }_{\text{Pressure}=0}
\\
&+\underbrace{
  \underbrace{
    \operatorname{Re}\left(
    \int_\Omega (\nu+\nu_t)\,\hat{\bm{u}}^H\bm{\cdot}\bm{\nabla}\bm{\cdot}[\bm{\nabla}\hat{\bm{u}}+(\bm{\nabla}\hat{\bm{u}})^T]\,\mathrm{d}\Omega\right)}_{(\nu+\nu_t) \text{ contribution without its spatial gradients}}
+ \underbrace{
     \operatorname{Re}\left(
     \int_\Omega \hat{\bm{u}}^H\bm{\cdot}\bm{\nabla}\nu_t\bm{\cdot}[\bm{\nabla}\hat{\bm{u}}+(\bm{\nabla}\hat{\bm{u}})^T]\,\mathrm{d}\Omega\right)}
     _{\bm{\nabla}\nu_t \text{ contribution}} 
}_{\text{Dissipation}}
\\
&\underbrace{
    -\operatorname{Re}\left(
    \int_{\Omega}
    s(\bm{x})\hat{\bm{u}}^H\hat{\bm{u}} \,
    \mathrm{d}\Omega
    \right)
}_{\text{Sponge}}.
\end{aligned}
\label{eq:energy_budget}
\end{equation}

The resulting budget allows for the identification and quantification of individual stabilizing and destabilizing contributions to the modal growth rate. In particular, the domain-integrated convection and pressure terms vanish under the boundary conditions employed here.

By applying the product rule, the dissipation term is decomposed into two contributions: one associated with the effective viscosity $\nu+\nu_t$ (without taking its spatial gradients into account) and one arising exclusively from the spatial gradients of the eddy viscosity $\nu_t$. The latter vanishes for a spatially uniform eddy viscosity. This decomposition allows for a separate assessment of the role of spatial variations in the eddy viscosity in the modal growth rate. The eddy viscosity is frozen in the linear operator (Sec.~\ref{sec:linear_framework}), so the budget contains no contribution associated with fluctuations of $\nu_t$.

The sponge term serves a purely numerical purpose and is non-zero only in the vicinity of the domain boundaries. It is introduced to suppress spurious boundary modes and provides an exclusively damping contribution to the growth rate. The sponge function $s(\bm{x})$ is described in Sec.~\ref{sec:numerical_setup}.

The base flow $\bar{\bm{u}}$ in Eq.~(\ref{eq:energy_budget}) denotes either the spanwise-homogeneous base flow or the deformed base flow $\bar{\bm{u}}_\alpha$ defined in Eq.~(\ref{eq:3D_mean}). Accordingly, $\nu_t$ denotes either the two-dimensional eddy viscosity field 2D~$\nu_t$ or its three-dimensional counterpart 3D~$\nu_t$, depending on the case considered.

\subsection{Numerical setup\label{sec:numerical_setup}}

Bounded by sidewalls, the homogeneous base flow is symmetric with respect to the symmetry plane sketched in Fig.~\ref{fig:setup}. Every solution of the linear problem is then either symmetric or antisymmetric with respect to that plane, so only one half of the channel needs to be discretized and the two sets of solutions together recover the full spectrum. 
Streamwise, the domain begins $0.7L_b$ upstream of the ramp and ends $7.5L_b$ downstream of the ramp. The height of the computational domain $h=2L_b$ corresponds to the experimental value.

\begin{figure}[b]
\centering
\def\svgwidth{0.6\columnwidth}
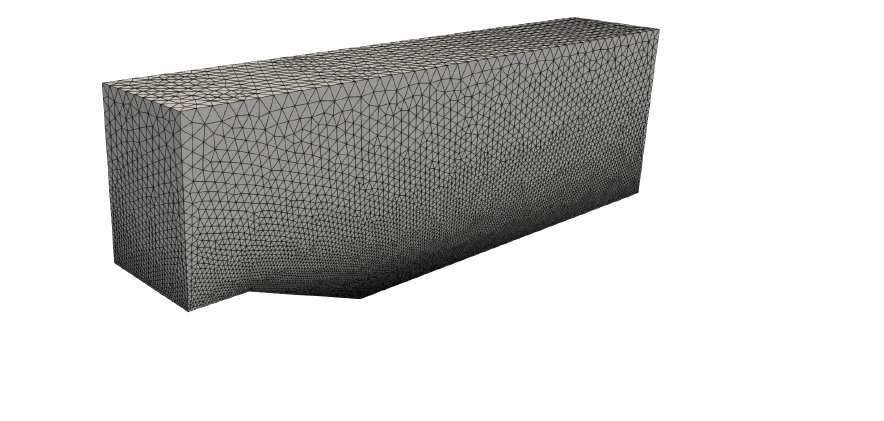
\caption{Mesh, dimensions and boundary positions used for the tri-global stability and resolvent analysis.}
\label{fig:LSA_mesh}
\end{figure}

Eigenmodes and resolvent modes are computed with the in-house code FELiCS \citep{FELiCS_JOSS}, which discretizes the problem with finite elements and passes it to a SLEPc-based solver for the eigenvalues and eigenvectors. Resolving all three spatial directions raises the size of the discretized operator by orders of magnitude compared with the bi-global case which results in significantly increased memory demand. The computations are run on a supercomputer, on the node with the largest available memory of $1.5\,\mathrm{TB}$. A distributed-memory (MPI) implementation is left for future work. The memory of a single node therefore sets the limit for the problem size in the present study. In the current implementation the resolvent analysis is more demanding compared to the modal analysis. The mesh used throughout this work is consequently the finest one on which stability and resolvent analysis can be performed on the same discretization, so that the two are directly comparable. The used unstructured mesh contains 1\,259\,117 tetrahedral cells, is displayed together with the boundary positions in Fig.~\ref{fig:LSA_mesh} and was generated with the open source software Gmsh \citep{gmsh}. It is locally refined around the separation bubble, as a well resolved reverse flow region proved essential for converged modal results.

The same constraint governs the streamwise extent of the domain. In linear analyses the domain is commonly made long enough for the modes to decay naturally before reaching the outlet, so that the boundary does not affect the solution. In the present case this is difficult to achieve. In \citet{FuchsJFM2026} and \citet{KlopschJFM2026} the stationary eigenmode was found to form a streamwise elongated structure that persists far downstream of reattachment and decays only slowly. In the bi-global setup, extending the domain accordingly was inexpensive, whereas in the tri-global setup every additional streamwise length enters the cell count in all three directions. The domain is therefore truncated more aggressively and is shorter both upstream and downstream of the ramp compared to the 2D RANS domain. Several combinations of streamwise domain length were tested to ensure that this treatment does not alter the results. These results are presented in Appendix~\ref{apppendix:domain_length}.

\begin{figure}[b]
\def\svgwidth{0.6\columnwidth}
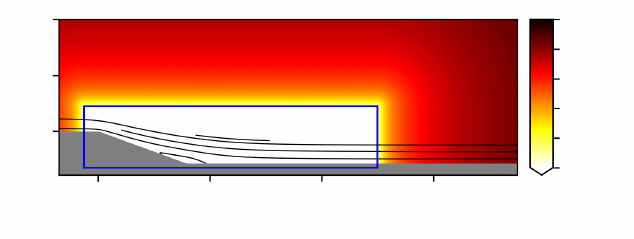
\caption{\label{fig:sponge}Sponge distribution applied to the linear system. Inside the rectangle marked in blue no damping is applied. Outside, the sponge value follows the squared distance to the rectangle and reaches a maximum value of 20 $s L_b / u_\infty$.}
\end{figure}

As the streamwise elongated structures are not decaying before reaching the outlet boundary, they have to be suppressed accordingly. This is done by employing a sponge region \citep{Bodony2006, Mani_sponge_2012, Colombo_sponge_2016}, that is realized through a dissipative term in the momentum balance [see Eq.~(\ref{eq:coherent_full})]. This sponge region is used to enforce the decay of the structures before they reach the outlet and to suppress spurious modes near the inlet and outlet, as well as unwanted free-stream modes. Its distribution is shown in Fig.~\ref{fig:sponge}. The sponge strength grows with the squared distance from a prescribed rectangle in the $x$-$y$ plane and is applied uniformly along the span. The resolvent analysis uses the same setup, with the forcing and response domains restricted to the region inside the rectangle so that the damping does not distort the gain values. Limiting the response domain to the PIV horizontal plane in the resolvent analysis has been tested and did not show a difference in response modes. The maximum sponge value is set to $s\, L_b/u_\infty = 20$. Values between 5 and 40 were tested, and 20 was found to be a suitable compromise between a decay that is fast enough to prevent the modes from reaching the outlet and a decay that is not too abrupt. Across this range, the growth rates changed by at most $\pm 8\%$, and the mode shapes inside the undamped region remained unchanged with a maximum alignment difference of $6.25\times 10^{-6}$ .

Table~\ref{tab:BCs} lists the boundary conditions imposed on the perturbation field. At the sidewall, a slip condition is applied for two reasons. First, one aim of this work is to test the standing-wave model introduced in our previous work \citep{FuchsJFM2026}, which relies on slip walls. Second, the spanwise-homogeneous base flow does not satisfy a no-slip sidewall itself, so forcing the perturbation to vanish there would not make the setup more realistic. For the 3D stability analysis also no-slip sidewall conditions were tested that besides driving the mode amplitude to zero in the vicinity of the wall did not lead to large differences in nodal structure of the mode shapes. %These results are documented in appendix~\ref{app:noslip}.

\begin{table*}
\caption{\label{tab:BCs}%
Boundary conditions imposed on the perturbation field in the tri-global analysis. Only one half of the channel is discretized, so that the sidewall at $z=0$ is resolved explicitly and the plane at $z=1.5 L_b$ carries either the symmetric or the antisymmetric condition. Both spectra together recover the spectrum of the full channel. The symbol $\partial_n$ denotes the derivative normal to the respective boundary.}
\begin{ruledtabular}
\begin{tabular}{llcccc}
\textrm{Boundary} & \textrm{Type} & $\hat{u}$ & $\hat{v}$ & $\hat{w}$ & $\hat{p}$ \\
\colrule
Inlet & homogeneous Dirichlet & $0$ & $0$ & $0$ & $0$ \\
Outlet & homogeneous Dirichlet & $0$ & $0$ & $0$ & $0$ \\
Top wall & no slip & $0$ & $0$ & $0$ & $\partial_n \hat{p}=0$ \\
Bottom wall & no slip & $0$ & $0$ & $0$ & $\partial_n \hat{p}=0$ \\
Sidewall & slip & $\partial_n \hat{u}=0$ & $\partial_n \hat{v}=0$ & $0$ & $\partial_n \hat{p}=0$ \\
\colrule
Symmetry plane & symmetric & $\partial_n \hat{u}=0$ & $\partial_n \hat{v}=0$ & $0$ & $\partial_n \hat{p}=0$ \\
Symmetry plane & antisymmetric & $0$ & $0$ & $\partial_n \hat{w}=0$ & $0$ \\
\end{tabular}
\end{ruledtabular}
\end{table*}

%======================================================================
\section{Results\label{sec:results}}
%======================================================================

The results are presented in three steps. First, the bi-global stability analysis and the standing-wave model of \citet{FuchsJFM2026} are briefly recalled. Second, the tri-global analysis is applied to the spanwise-homogeneous mean flow, for which the numerical convergence is assessed and the spanwise domain length is varied. Third, the leading mode is compared with the experimentally reconstructed three-dimensional mean flow, and the stability and resolvent analyses are repeated on a mean flow deformed by this mode.

\subsection{Bi-global stability analysis and standing-wave model}
\label{sec:results_biglobal}

\begin{figure}[b]
\centering
\def\svgwidth{1.0\columnwidth}
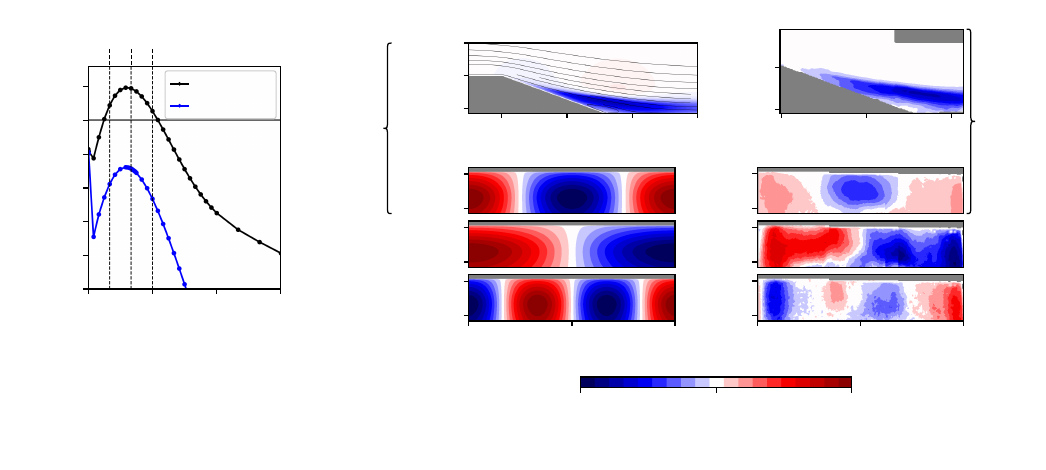
\caption{Comparison of the bi-global stability analysis with the SPOD modes. (a) Eigenvalue spectra for a range of spanwise wavenumbers $\beta$. $\gamma$ is the eddy-viscosity scaling factor. (b) Real part of the $u$-component of the stationary eigenmode; the top panel shows the symmetry plane at $L_z/\lambda_z=1$, which is close to the wavenumber of maximum growth and yields the largest alignment with the leading SPOD mode, and the three lower panels show the horizontal plane at $L_z/\lambda_z=1$, $0.5$ and $1.5$. (c) Leading SPOD mode in the symmetry plane (top) and leading, subleading and third SPOD modes in the horizontal plane at $\St=0.01$ (lower panels). Figure adapted from \citet{FuchsJFM2026}.}
\label{fig:biglobal_spectrum_LSA_SPOD}
\end{figure}

The bi-global stability analysis and the standing-wave model were presented in a previous study (\citet{FuchsJFM2026}). A brief summary is provided here, focusing on the aspects relevant to the subsequent analysis. Since the underlying base flow is two-dimensional (see Sec.~\ref{sec:base_flow_2D}), the spanwise direction is resolved through a wavenumber $\beta$ in the perturbation ansatz. 
The resulting spectra are shown in Fig.~\ref{fig:biglobal_spectrum_LSA_SPOD}(a). The leading eigenvalues are consistently stationary, $\St=0$, and for spanwise wavenumbers $\frac{\beta}{2\pi}L_b$ between 0.125 and 0.54 the growth rates are unstable, peaking at 0.3. In \citet{FuchsJFM2026} the eddy viscosity was multiplied by a factor $\gamma=3$, which lowered the growth rates of the leading stationary modes far enough to create a stable spectrum, which is a prerequisite for performing resolvent analysis, since unstable eigenvalues produce singularities in the gain at the zero-line crossings. Mode shapes are shown in Fig.~\ref{fig:biglobal_spectrum_LSA_SPOD}(b) for three selected wavenumbers. In the symmetry plane the mode extends from the separation region to far downstream of reattachment, so that it forms a large-scale streamwise-elongated structure. In the horizontal plane the three wavenumbers produce spanwise patterns with a different number of nodes and antinodes.

The stationary eigenmodes in Fig.~\ref{fig:biglobal_spectrum_LSA_SPOD}(b) exhibit the same spanwise patterns as the SPOD modes in Fig.~\ref{fig:biglobal_spectrum_LSA_SPOD}(c), with the number of nodes and antinodes set by the chosen wavenumber. They cannot, however, represent the standing-wave character of the measured modes: the bi-global ansatz assumes an infinite spanwise domain that poses no restrictions on the spanwise wavenumbers, and it admits only waves traveling in the spanwise direction, so that the dynamics predicted by a resolvent analysis on this base flow would consist of structures drifting along the span, even though the mode shapes agree with the measured ones. Motivated by the standing-wave character of the SPOD modes and by the position of their antinodes at the walls, a standing-wave model was therefore constructed in \citet{FuchsJFM2026} from two counter-traveling bi-global modes. The three admissible wavenumbers with the longest wavelengths reproduce the leading, subleading and third SPOD modes and yield the highest alignment at $L_z/\lambda_z = 1$, $0.5$ and $1.5$, respectively. Comparing Fig.~\ref{fig:biglobal_spectrum_LSA_SPOD}(b) and (c), the agreement between the model and the measurements is very good: the eigenmode in the symmetry plane reproduces the streamwise extent and the wall-normal shape of the leading SPOD mode, and the eigenmodes at the three selected wavenumbers reproduce the three horizontal-plane SPOD mode shapes, including the number of nodes, their spanwise positions and the antinodes at the sidewalls. All three lie within the range of wavenumbers with high gain. The wavenumbers observed in the SPOD are fixed by the condition imposed by the sidewalls, which suggests that compatibility with the sidewalls governs the mode selection, while the gain plays a secondary role. In this model, however, the sidewalls enter only implicitly through the superposition, and the base flow remains spanwise homogeneous. Both aspects are addressed in the following by resolving the sidewalls explicitly in a tri-global framework.

\subsection{Tri-global stability analysis on the spanwise-homogeneous mean flow} \label{sec:3D_LSA_results}

This section presents a tri-global stability analysis that tests whether the standing wave pattern of the low-frequency modes is recovered when the sidewalls are explicitly accounted for in the linear operator.  The analysis uses the spanwise-homogeneous base flow introduced in Sec.~\ref{sec:base_flow_3D_spanwise_homogeneous}, which is obtained by uniformly extending the two-dimensional RANS base flow of Sec.~\ref{sec:base_flow_2D} in the spanwise direction, yielding a spanwise-homogeneous base flow defined on a three-dimensional domain.

\begin{figure}[b]
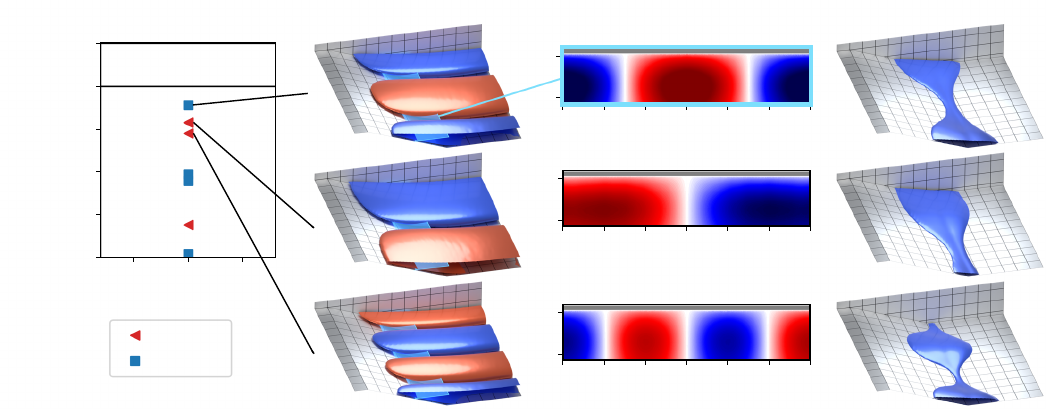
\caption{\label{fig:3D_LSA_results}Tri-global linear stability analysis. (a) Spectrum of the symmetric and antisymmetric eigenvalues, with the three leading eigenmodes selected for panels (b), (c) and (d). Panels (b) show the real part of the $\hat{u}$ component of the eigenmode, where red and blue isosurfaces denote $\pm0.15$ of the mode maximum and the transparent light blue surface indicates the horizontal PIV measurement plane. Panels (c) show the mode in that plane, normalized by the maximum of $|\mathrm{Re}(\hat{u})|$ in that plane. Panels (d) show the imprint of the mode on the base flow, obtained by adding the normalized mode scaled by $\alpha = 0.2$ to the spanwise-homogeneous mean field. The blue isosurface marks $\bar{u}=0$.}
\end{figure}

Figure~\ref{fig:3D_LSA_results} presents the results for the spanwise-homogeneous base flow with slip sidewalls. As discussed in Sec.~\ref{sec:numerical_setup}, the eigenvalue problem is solved on one half of the channel, once with a symmetric and once with an antisymmetric condition at the symmetry plane, so that the two spectra together recover the full one. The spectrum in Fig.~\ref{fig:3D_LSA_results}(a) contains both sets of eigenvalues. All of them are found at zero real frequency. Their growth rates are negative. % with the selected baseline mesh.
The three leading eigenvalues are closely spaced.

To illustrate how the eigenmodes would act on the flow, a synthetic field is constructed as described in Eq.~(\ref{eq:3D_mean}), where the spanwise-homogeneous base flow is superposed with the eigenmode scaled by the amplitude $\alpha = 0.2$ that is chosen for illustrative purposes. The resulting fields are displayed in Fig.~\ref{fig:3D_LSA_results}(d), where the $\bar{u}=0$ isosurface marks the position and extent of the reverse flow region. To have the eigenmode deform the base flow would require the mode to be unstable, which is not the case for the growth rates obtained here. The absolute level of the growth rate is, however, subject to numerical and modeling uncertainties that are addressed at the end of this section.

The leading eigenmode shown in the top row of Fig.~\ref{fig:3D_LSA_results} is symmetric. The real part of its $\hat{u}$ component is shown as an isosurface in Fig.~\ref{fig:3D_LSA_results}(b) and in the horizontal PIV plane in Fig.~\ref{fig:3D_LSA_results}(c). It exhibits two nodes each centered between the symmetry plane and the sidewalls, with antinodes at the sidewalls, and along the centerline. Its imprint on the base flow, shown in Fig.~\ref{fig:3D_LSA_results}(d), reduces the bubble size along the centerline and enlarges it towards the sidewalls. Since the framework is linear, the sign of the mode is arbitrary, so the opposite deformation is described equally well.

The second eigenmode is antisymmetric, with a single node along the centerline and antinodes at the sidewalls. Its imprint corresponds to a symmetry-breaking displacement of the bubble, shifting it towards one sidewall.

The third eigenmode is antisymmetric as well and exhibits three nodes between the sidewalls, the central one coinciding with the symmetry plane. Its imprint resembles one and a half bubbles across the span, again breaking the spanwise symmetry, with a large separated region towards one sidewall and a small one towards the other.

With the sidewalls resolved in the linear operator, the three leading eigenmodes are stationary and agree with the superposed bi-global modes of the standing-wave model (Fig.~\ref{fig:biglobal_spectrum_LSA_SPOD}(b)) in their shape and in the spanwise positions of their nodes and antinodes. They also match the leading, subleading and third SPOD modes of the horizontal plane (Fig.~\ref{fig:SPOD}), and their order by growth rate follows the order of the SPOD modes by energy. The tri-global results therefore confirm the standing-wave model of \citet{FuchsJFM2026} a posteriori. In that model, the sidewalls entered only through the superposition of two counter-traveling bi-global modes, whereas here the same spanwise structure follows from a linear operator that contains the sidewalls. This supports the interpretation of the sidewalls as reflectors that select the admissible spanwise wavelengths. Since the eigenmodes are stationary, the standing wave character of the low-frequency dynamics itself is examined with the resolvent analysis in Sec.~\ref{sec:RA_results}. Before the setup is used for further analyses, the numerical convergence of the growth rates is assessed, since their sign is decisive for the interpretation of the stationary mode.

\subsubsection{Mesh independence \label{sec:mesh_Independence_and_growth_rate}}

The convergence of the stability results is assessed separately for the growth rate and for the shape of the leading eigenmode. A sequence of meshes with increasing cell count $n$ is considered. The growth rates of the five finest meshes are fitted in a least-squares sense with
\begin{equation} \sigma(n) = -\frac{a}{n+b} + \sigma_\infty, \label{eq:mesh_fit}
\end{equation}
where $\sigma_\infty$ is the value approached for $n \to \infty$ and therefore serves as an estimate of the mesh-converged growth rate. The convergence of the mode shape is quantified by the alignment $A(n)$ given in Eq.~(\ref{eq:alignment}), computed between the leading eigenmode of a mesh with $n$ cells and the leading eigenmode of the finest available mesh. Both modes are interpolated onto a common grid before the inner product is evaluated.

\begin{figure}[b]
\def\svgwidth{0.9\columnwidth}
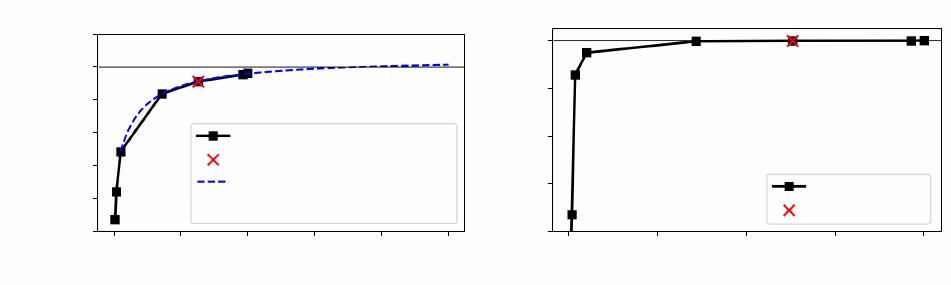
\caption{Tri-global stability analysis with symmetric boundary conditions. (a) Growth rate of the leading eigenvalue as a function of the tetrahedral volume cell count $n$ in the mesh. The dashed line denotes the least-squares fit in Eq.~(\ref{eq:mesh_fit}) based on the five finest meshes. (b) Alignment [Eq.~(\ref{eq:alignment})] of the corresponding leading eigenmode with the leading eigenmode of the finest mesh. All leading eigenvalues are stationary, $\omega=0$.} \label{fig:mesh_study_3D}
\end{figure}

Figure~\ref{fig:mesh_study_3D}(a) shows the growth rate of the tri-global analysis with symmetric boundary conditions. The growth rate increases with resolution and remains negative for the finest mesh that can be handled with the available memory of $1.5\,\mathrm{TB}$. The trend of the data and the fitted value $\sigma_\infty L_b/u_\infty\approx0.014$ suggest that meshes with about one order of magnitude more cells would yield an unstable leading eigenvalue. The alignment in Fig.~\ref{fig:mesh_study_3D}(b) behaves differently: meshes an order of magnitude coarser than the finest one already reach values close to one. The mode shape can therefore be regarded as converged, while the growth rate would require a considerably finer discretization.

The mesh study presented in Fig.~\ref{fig:mesh_study_3D} therefore shows that the growth rate of the leading eigenmode increases with mesh refinement and reveals that the mode is expected to become unstable on meshes beyond numerical feasibility. This suggests that the leading stationary mode may in fact be unstable, and that the damping obtained here is a consequence of the limited resolution rather than of the flow itself. 

Two further aspects might affect the absolute values of the growth rates. In their study on stall cells, \citet{SarrasJfM2024} report that stationary modes found to be unstable with a frozen eddy viscosity become stable once the perturbation of the eddy viscosity is retained, indicating that the growth rates depend on how the turbulence closure is modeled. Similarly, \citet{Klopsch2026_TSFP} found that the growth rate is highly sensitive to the turbulence modeling in the linearized equations. 
In addition, the RANS mean flow that is used underestimates the reverse-flow magnitude compared with the PIV measurement (Fig.~\ref{fig:PIV_RANS}), as discussed in \citet{FuchsJFM2026} (7\% in the RANS mean versus 13\% in the PIV mean), and the growth rate of the stationary eigenmode is known to depend on the reverse-flow strength \citep{Rodrguez2010, SavarinoJFM2025, Scholten2026}. A base flow that reproduces the measured reverse flow more closely would therefore likely yield a larger growth rate. We consequently expect the stationary mode to be weakly unstable in the physical flow.

\subsection{Tri-global stability analysis for different spanwise domain lengths\label{sec:domain_width_study}}

With the setup validated, the sidewall spacing is now varied. The question is how the flow responds to a wider or a narrower channel, whether more than one separated region forms across the span, and whether the mode found above is still the leading one once the span is reduced. The spanwise domain length $L_z$ can be varied directly because the sidewalls are now part of the linear operator. This is not possible within the standing-wave model, in which $L_z$ enters only as a selection rule for the admissible wavenumbers. In this section we vary $L_z$ between $0.4L_{z,\mathrm{exp}}$ and $2.2L_{z,\mathrm{exp}}$, where $L_{z,\mathrm{exp}}=0.6\,\mathrm{m}$ denotes the width of the test section, and examine which mode is selected in each case. The same two-dimensional RANS field is extruded along the span for every width. Since it is two-dimensional, it carries no information on the spanwise extent of the channel, so that varying $L_z$ acts on the linear operator alone and leaves the underlying base flow unchanged.

As shown in Fig.~\ref{fig:mesh_study_3D}, the mesh resolution affects the growth rates, while the mode shapes remain unchanged. To keep the cases comparable, the mesh generation is parameterized by scaling factors, so that varying the domain width yields meshes of different total cell count but of identical local cell size. The corresponding half domain meshes contain $0.5\times10^6$ cells for $L_z/L_{z,\mathrm{exp}}=0.4$ and $2.1\times10^6$ cells for $L_z/L_{z,\mathrm{exp}}=1.6$. Beyond $L_z/L_{z,\mathrm{exp}}=1.6$ these mesh parameters cannot be retained, since the single-node memory required exceeds the $1.5\,\mathrm{TB}$ available. It is therefore a hard limit imposed by the current configuration. The mesh parameters were therefore coarsened for $L_z/L_{z,\mathrm{exp}}=1.8$, $2.0$ and $2.2$, giving $1.7\times10^6$, $1.9\times10^6$ and $2.1\times10^6$ cells. Since coarser meshes yield lower growth rates (Fig.~\ref{fig:mesh_study_3D}), the growth rates of these three cases are underestimated more strongly than those of the narrower domains.

\begin{figure}[b]
\centering
\def\svgwidth{0.75\columnwidth}
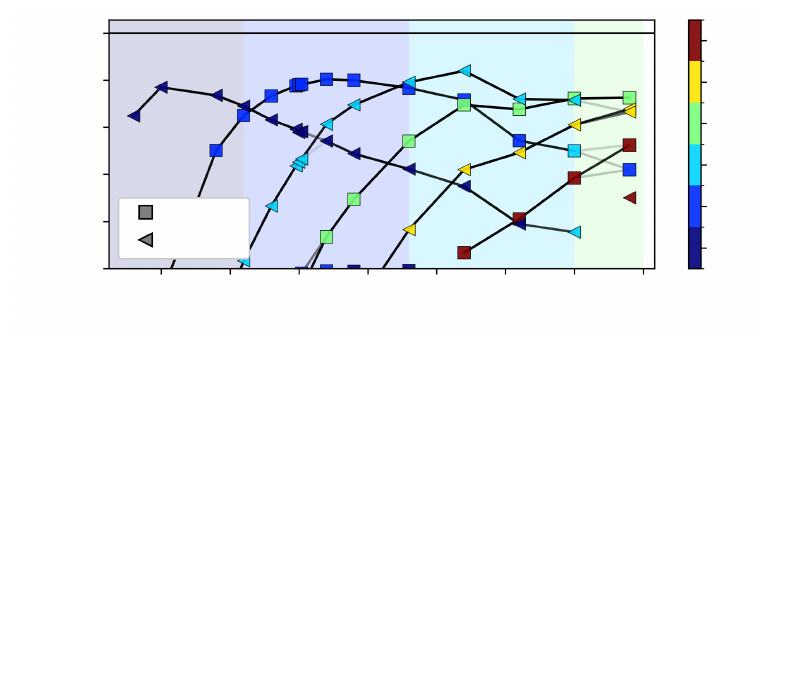
\caption{Eigenvalue spectra of the tri-global LSA for different spanwise domain lengths $L_z/L_{z,\mathrm{exp}}$, with $L_{z,\mathrm{exp}}=0.6\,\mathrm{m}$. Marker symbols distinguish the symmetric and antisymmetric solutions with respect to the symmetry plane, while marker color and background shading indicate the number of spanwise nodes between the sidewalls of the leading mode. Lines connect eigenvalues of neighboring domain lengths whose mode shapes have an alignment above $0.5$, drawn thick and solid above $0.8$ and semi-transparent between $0.5$ and $0.8$. Panels (a) to (d) show the leading eigenmode of each region for $L_z/L_{z,\mathrm{exp}}=0.5$, $1.1$, $1.6$ and $2.2$: (i) real part of the streamwise velocity component, with red and blue isosurfaces as in Fig.~\ref{fig:3D_LSA_results}(b), and (ii) imprint of the eigenmode on the mean flow, obtained with $\alpha=0.2$ as in Fig.~\ref{fig:3D_LSA_results}(d).}
\label{fig:L_study}
\end{figure}

Figure~\ref{fig:L_study} shows the leading eigenvalues of the tri-global stability analysis as a function of the spanwise domain length $L_z/L_{z,\mathrm{exp}}$. Eigenvalues at neighboring domain lengths are connected when their mode shapes are similar, which is measured by the alignment defined in Eq.~(\ref{eq:alignment}). This allows each branch to be followed across the range of $L_z$. The background shading and marker color give the number of spanwise nodes of the leading eigenmode and thereby divide the range of $L_z$ into regions. The branch carrying the largest growth rate changes with the domain length, and four regions can be distinguished in which the leading mode has one, two, three and four spanwise nodes. One representative eigenmode of each region is shown in panels (a) to (d). Panels (i) show the real part of the streamwise velocity component, where the nodes can be counted as the gaps between the red and blue isosurfaces. Panels (ii) show the imprint of the eigenmode on the base flow, constructed as in Fig.~\ref{fig:3D_LSA_results}(d). In the narrowest domains (a) the leading mode has a single node on the centerline and shifts the separation bubble towards one sidewall. In region (b), the leading mode has two nodes and reduces the bubble size along the centerline while enlarging it towards the sidewalls. This region therefore reproduces the topology observed in the experiment and recovers the mode discussed in Sec.~\ref{sec:3D_LSA_results}. In region (c) the leading mode has three nodes and forms one and a half bubbles across the span, with a large separated region towards one sidewall and a smaller one towards the other. In the widest domains (d) the leading mode has four nodes, so that two bubbles are formed. Because of the coarser meshes described above, the branches for $L_z/L_{z,\mathrm{exp}}=1.8$, $2.0$ and $2.2$ appear shifted downward.

The spanwise domain length therefore governs how many separation bubbles form across the span. In a narrow channel the mode observed in the experiment is no longer the leading one, and a bubble attached to one sidewall is expected instead. In a wide channel a second bubble appears, and the number of bubbles grows roughly with the channel width. In the presented setup, with the given spanwise-homogeneous mean flow, the sidewall spacing selects which mode is leading and thereby governs the number of separation bubbles that appear. This supports the interpretation of the sidewalls as the selector of the spanwise wavenumber, now obtained without the standing wave construction.

%%%%%%%%%%%%%%%%%%%%%%%%%%%%%%%%%%%%%%
\subsection{Tri-global stability analysis on the deformed base flow} \label{sec:alpha_study}
\begin{figure}[b]
\centering
\def\svgwidth{0.85\columnwidth}
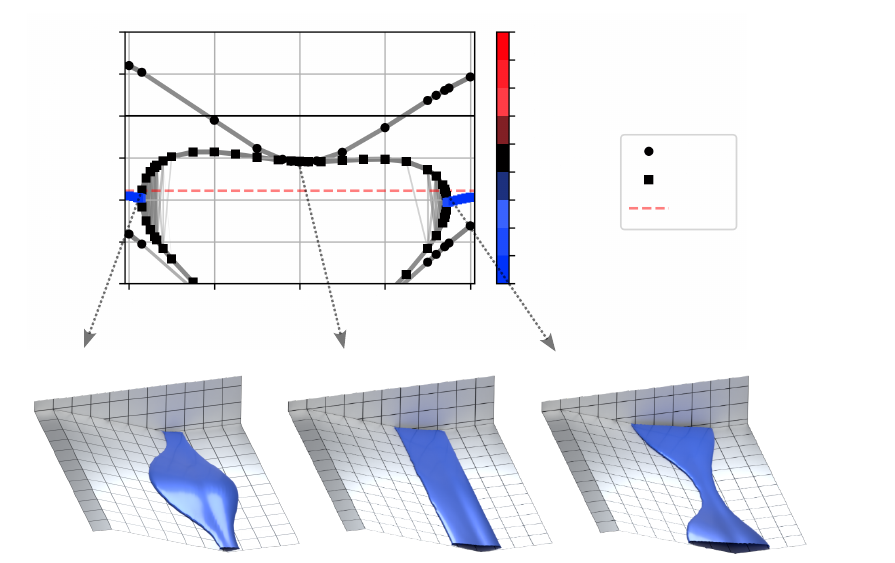\caption{(a) Tri-global LSA spectra of the deformed base flow for $-0.2\le\alpha\le0.2$, obtained with the spanwise-homogeneous eddy viscosity 2D~$\nu_t$ of the RANS base flow and with the three-dimensional eddy viscosity 3D~$\nu_t$ of the mixing length model. Eigenvalues of neighboring $\alpha$ are connected by lines if the alignment of their eigenmodes [see Eq.~(\ref{eq:alignment})] exceeds $0.7$. Lines become thicker and more opaque with increasing alignment. The red dashed line marks the corrected stability threshold $\sigma_0^\star L_b/u_\infty=-0.036$ estimated from the mesh study in Fig.~\ref{fig:mesh_study_3D}. (b)--(d) Isosurface $\bar{u}=0$ of the deformed base flow, defined in Eq.~(\ref{eq:3D_mean}), for $\alpha=-0.185,0.0,0.17$.}
\label{fig:alpha_spectra}
\end{figure}

The tri-global stability analysis is now extended to a spanwise-inhomogeneous base flow to investigate the effect of a finite-amplitude deformation induced by the leading stationary mode. The mesh study in Sec.~\ref{sec:mesh_Independence_and_growth_rate}, together with the modeling uncertainties discussed there, suggests that this mode is weakly unstable on the spanwise-homogeneous base flow. If unstable, the mode is expected to grow slowly, introducing spanwise variations into the initially spanwise-homogeneous base flow until nonlinear effects limit its amplitude. Since a linear stability analysis of the spanwise-homogeneous base flow cannot capture this nonlinear saturation, the resulting finite-amplitude state is approximated by explicitly imposing the modal deformation. To this end, we consider the deformed base flow $\bar{\bm{u}}_{\alpha}(x,y,z)$ defined in Eq.~(\ref{eq:3D_mean}), obtained by superposing the spanwise-homogeneous base flow and the leading stationary tri-global eigenmode, scaled by the parameter $\alpha$. For $\alpha>0$, the bubble size is reduced along the centerline and increased toward the sidewalls, as shown in Fig.~\ref{fig:alpha_spectra}(d). For $\alpha<0$, the deformation is reversed, with a larger bubble along the centerline and a smaller one toward the sidewalls, as shown in Fig.~\ref{fig:alpha_spectra}(b). Since the sign of a linear eigenmode is arbitrary, both signs of $\alpha$ are considered.

The deformed base flow is combined with two eddy viscosity fields, introduced in Sec.~\ref{sec:base_flow_3D}. In the first case, the spanwise-homogeneous eddy viscosity 2D~$\nu_t$ of the RANS base flow is retained, so the eddy viscosity does not change with base flow deformation. In the second case, the three-dimensional eddy viscosity 3D~$\nu_t$ of the mixing length model is used, which follows the local shear of the deformed base flow. Both cases are simplifications; the deformed base flow is not a solution of the RANS equations, the mixing length is kept at its two-dimensional distribution, and the eddy viscosity is frozen in the linear operator. The comparison is therefore intended to isolate the effect of a spanwise redistribution of the eddy viscosity on the stationary mode, not to provide a self-consistent turbulence closure for the deformed state.

\begin{figure}[b]
\def\svgwidth{0.9\columnwidth}
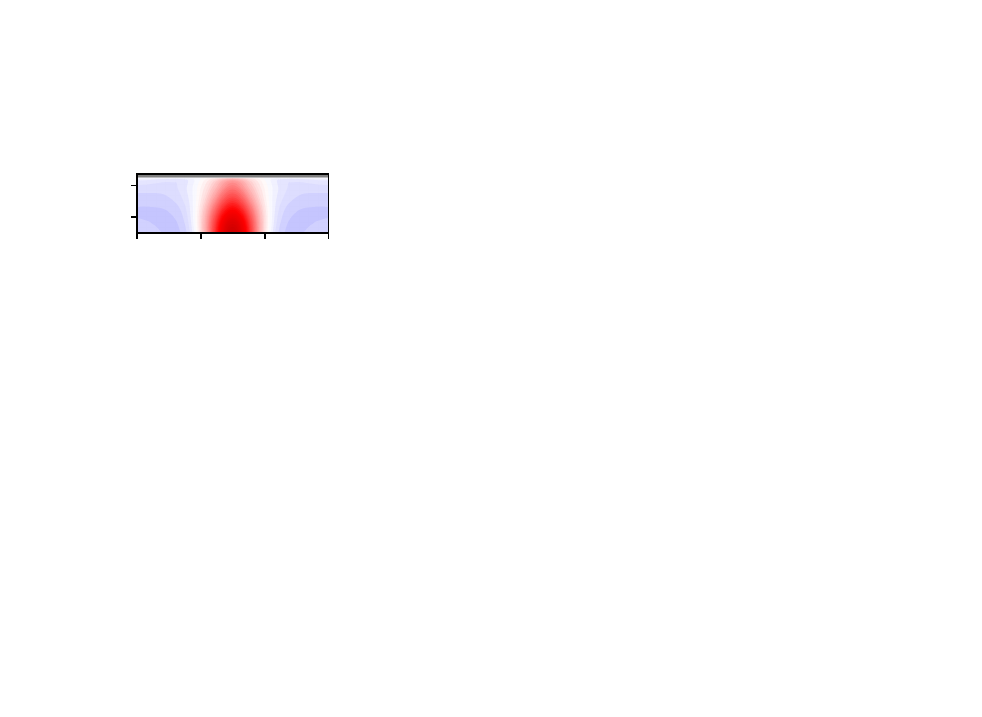
\caption{Leading tri-global eigenmode for the deformed base flows with $\alpha=-0.185$, $0.1$ and $0.17$ and for the spanwise-homogeneous base flow ($\alpha=0$), arranged in columns. The top three rows are obtained with the spanwise-homogeneous eddy viscosity (2D~$\nu_t$) and the bottom three rows with the three-dimensional eddy viscosity (3D~$\nu_t$). Within each group, the first row shows isosurfaces of $\mathrm{Re}(\hat{u})$ at $\pm15\%$ of the maximum of $|\mathrm{Re}(\hat{u})|$ over the whole domain (red, positive; blue, negative). The second row shows $\mathrm{Re}(\hat{u})$ in the horizontal plane, normalized by the maximum in the plane. The third row shows the eddy viscosity in the same plane, which is normalized by the maximum of the 2D~$\nu_t$ field. Note that the horizontal plane shown here lies at $y/L_b=-0.5$, not at the PIV plane ($y/L_b=-0.345$, Fig.~\ref{fig:setup}(b)). We chose this plane because it passes through the region where 2D~$\nu_t$ is largest and the spanwise variations are more visible.}
\label{fig:alpha_modes_and_nuts}
\end{figure}

The model has three main limitations. First, the deformation is imposed by superposing a linear eigenmode, so nonlinear interactions are not represented, and the results become less reliable for large $|\alpha|$. Second, the deformation is always constructed from the eigenmode of the spanwise-homogeneous base flow, although the leading eigenmode itself changes with $\alpha$ (Fig.~\ref{fig:alpha_modes_and_nuts}). And finally, turbulence modeling with an eddy viscosity is a simplification. However, the presented analysis is not intended as a predictive model. We instead attempt to derive a physics-based model that helps to interpret the experimental observations.

Figure~\ref{fig:alpha_spectra}(a) shows the leading part of the eigenvalue spectra for $-0.2\le\alpha\le0.2$. Lines connect eigenvalues at neighboring $\alpha$ when the alignment of their eigenmodes exceeds $0.7$, and their thickness and opacity increase with the alignment. All cases are computed on the same mesh, which underestimates the growth rate according to the mesh study shown in Fig.~\ref{fig:mesh_study_3D}. To account for this, we estimate a corrected stability threshold $\sigma_0^\star=\sigma(n_\mathrm{base})-\sigma_\infty$, where $\sigma(n_\mathrm{base})$ is the growth rate of the leading eigenvalue at $\alpha=0$ on the baseline mesh and $\sigma_\infty$ is the extrapolated value from Eq.~(\ref{eq:mesh_fit}), which gives $\sigma_0^\star L_b/u_\infty=-0.036$. Eigenvalues above the red dashed line $\sigma=\sigma_0^\star$ would therefore be unstable on an infinitely fine mesh, according to the mesh study (Sec.~\ref{sec:mesh_Independence_and_growth_rate}) and the convergence approximation with Eq.~(\ref{eq:mesh_fit}). This estimate assumes that the discretization error of the growth rate depends only weakly on $\alpha$ and on the eddy viscosity field. It should be regarded as an approximate threshold rather than an exact one.

With the spanwise-homogeneous eddy viscosity 2D~$\nu_t$, the growth rate of the leading eigenvalue increases with the deformation for both positive and negative $\alpha$, and no saturation occurs within the considered range. In this case, the deformation further destabilizes the stationary mode. In contrast, with the three-dimensional eddy viscosity 3D~$\nu_t$, the growth rate remains approximately constant for $|\alpha|<0.1$ and decreases for larger deformations. For both signs of $\alpha$, it drops below the corrected threshold $\sigma_0^\star$, at $\alpha\approx0.17$ and at $\alpha\approx-0.185$. These two deformed base flows can be interpreted as estimates of the finite-amplitude states at which the initially unstable stationary mode saturates, one with a positive and one with a negative mode amplitude. 

% I like this paragraph, but the eigenvalue collision is a secondary observation, the most important fact is that only when the 3D nut is used the eigenvalues saturate for both positive and negative deformations. 
Beyond the saturation points, the alignment lines in Fig.~\ref{fig:alpha_spectra}(a) show that the leading eigenmode increasingly resembles the subleading eigenmode. The two eigenvalues approach each other along the real axis and collide at $\alpha\approx0.173$ and $\alpha\approx-0.186$, which lies beyond the deformation at which the growth rate reaches $\sigma_0^\star$. At the collision, the two eigenmodes become identical, and for larger $|\alpha|$ the eigenvalues leave the real axis as a complex-conjugate pair with small frequencies of opposite sign. Such a merging of both eigenvalues and eigenmodes is characteristic of an exceptional point \cite{Heiss_2004_exceptional_point, Mensah_2018_exceptional_point, Orchini_2020_JFM}, and since it lies close to the corrected threshold $\sigma_0^\star$, it approximately marks the point where a stationary and an oscillatory eigenvalue meet near zero growth rate. The eigenvalue collision is also shown in the complex plane in Fig.~\ref{fig:zero_eigenvalue_collision} together with more details in Appendix~\ref{sec:zero_eigenvalue_collision}. With 2D~$\nu_t$, no collision is observed in the considered range of $\alpha$.

Figure~\ref{fig:alpha_modes_and_nuts} shows the streamwise velocity component of the leading eigenmode together with the corresponding eddy viscosity field in the horizontal plane for base flows with $\alpha=-0.185$, $0$, $0.1$ and $0.17$. For $\alpha=0.1$, the mode shapes obtained with both eddy viscosities are similar and retain the structure found with the spanwise-homogeneous base flow ($\alpha=0$). For larger positive deformation ($\alpha=0.17$), the nodes move toward the sidewalls, so the structures near the sidewalls become narrower while their amplitude increases. Here, the choice of the eddy viscosity field also affects the mode shape, and the eigenmodes obtained with 2D~$\nu_t$ and 3D~$\nu_t$ differ more noticeably. For large negative deformation ($\alpha=-0.185$) and 2D~$\nu_t$, the nodes move toward the center, creating a narrower central structure with a larger amplitude. With 3D~$\nu_t$, the central structure narrows less, but its amplitude also increases.

\begin{figure}[t]
\centering
\def\svgwidth{0.85\columnwidth}
%% Creator: Inkscape 1.4.2 (f4327f4, 2025-05-13), www.inkscape.org
%% Accompanies image file 'mode_comparison_PINN_v2.pdf' (pdf, eps, ps)
\begingroup%
  \makeatletter%
  \providecommand\color[2][]{%
    \errmessage{(Inkscape) Color is used for the text in Inkscape, but the package 'color.sty' is not loaded}%
    \renewcommand\color[2][]{}%
  }%
  \providecommand\transparent[1]{%
    \errmessage{(Inkscape) Transparency is used (non-zero) for the text in Inkscape, but the package 'transparent.sty' is not loaded}%
    \renewcommand\transparent[1]{}%
  }%
  \providecommand\rotatebox[2]{#2}%
  \newcommand*\fsize{\dimexpr\f@size pt\relax}%
  \newcommand*\lineheight[1]{\fontsize{\fsize}{#1\fsize}\selectfont}%
  \ifx\svgwidth\undefined%
    \setlength{\unitlength}{163.69373712bp}%
    \ifx\svgscale\undefined%
      \relax%
    \else%
      \setlength{\unitlength}{\unitlength * \real{\svgscale}}%
    \fi%
  \else%
    \setlength{\unitlength}{\svgwidth}%
  \fi%
  \global\let\svgwidth\undefined%
  \global\let\svgscale\undefined%
  \makeatother%
  \begin{picture}(1,0.25618972)%
    \lineheight{1}%
    \setlength\tabcolsep{0pt}%
    \put(0.13939765,0.24284727){\color[rgb]{0,0,0}\makebox(0,0)[t]{\lineheight{1.25}\smash{\begin{tabular}[t]{c}(a) baseflow deformed with mode\\from spanwise homogeneous LSA\end{tabular}}}}%
    \put(0.48813888,0.24158176){\color[rgb]{0,0,0}\makebox(0,0)[t]{\lineheight{1.25}\smash{\begin{tabular}[t]{c}(b) baseflow deformed with mode\\from spanwise inhomogeneous LSA\end{tabular}}}}%
    \put(0.8310613,0.24158176){\color[rgb]{0,0,0}\makebox(0,0)[t]{\lineheight{1.25}\smash{\begin{tabular}[t]{c}(c) 3D mean flow from experiment\end{tabular}}}}%
    \put(0,0){\includegraphics[width=\unitlength,page=1]{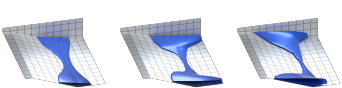}}%
  \end{picture}%
\endgroup%
\caption{Comparison of deformed base flows with the 3D mean flow. All panels show the isosurface $\bar{u}=0$, which marks the size and position of the separation bubble. (a) Deformed base flow $\bar{\bm{u}}_{0.17}$ using spanwise homogeneous base flow $\bar{\bm{u}}(x,y)$ deformed with leading eigenmode of spanwise homogeneous base flow scaled with $\alpha=0.17$ as defined in Eq.~(\ref{eq:3D_mean}) and shown in Fig.~\ref{fig:alpha_spectra}(d). (b) Spanwise-homogeneous base flow $\bar{\bm{u}}(x,y)$ superposed with the leading eigenmode of the deformed base flow shown in (a), normalized as in Eq.~(\ref{eq:3D_mean}) and scaled with $-0.5$. (c) 3D mean flow reconstructed from the experiment by \citet{SteinfurthPINN_PoF2024}. }\label{fig:deformed_mode_shapes_compared_with_PINN}
\end{figure}

The deformed base flow at the saturation point can be compared with the 3D mean flow reconstructed from the experiment by \citet{SteinfurthPINN_PoF2024}. Figure~\ref{fig:deformed_mode_shapes_compared_with_PINN}(a) shows the deformed base flow at $\alpha=0.17$, where the growth rate obtained with 3D~$\nu_t$ reaches the corrected stability threshold. The bubble is small along the centerline and large toward the sidewalls, which is the topology of the 3D mean flow in panel (c). At this deformation, the nodes of the leading eigenmode have moved toward the sidewalls (Fig.~\ref{fig:alpha_modes_and_nuts}). 

Figure~\ref{fig:deformed_mode_shapes_compared_with_PINN}(b) shows the spanwise-homogeneous base flow superposed with the eigenmode obtained from a stability analysis using the deformed state shown in panel (a) normalized as in Eq.~(\ref{eq:3D_mean}) and scaled with $-0.5$. The amplitude is large compared with the saturation amplitude and is chosen only to illustrate that the resulting field becomes very similar to the 3D mean flow when the eigenmode of the deformed base flow is imposed with a large amplitude. This comparison shows that the state at which the growth rate saturates shares the main topological feature of the measured mean flow: In both flows, the bubble is small along the centerline and large toward the sidewalls. This suggests that the large bubble near the sidewalls is not caused by corner effects alone, but may also arise from the growth of the stationary eigenmode.

Three conclusions can be drawn from these results. First, the stationary eigenmode found on the spanwise-homogeneous base flow persists when the base flow is deformed, and at larger deformation its nodes move toward the sidewalls. Second, the spanwise distribution of the eddy viscosity is decisive for the growth rate. When the eddy viscosity does not respond to the deformation, the growth rate increases with $|\alpha|$. When it follows the local shear of the deformed base flow, the growth rate decreases at large deformation and reaches the corrected threshold for both signs of $\alpha$. The three-dimensional turbulent effects accounted for by the eddy viscosity therefore provide a possible mechanism for an amplitude-dependent stabilization of the stationary mode. Third, this stabilization yields two preferred three-dimensional states, described by positive and negative amplitudes of the same mode. Such a pair of states is consistent with the bistable dynamics inferred from the experimental amplitude statistics by \citet{SteinfurthPRF2026}, where turbulent forcing drives intermittent switching between a contracted and an expanded bubble in the core region. The origin of the stabilization by the three-dimensional eddy viscosity is examined in the following by means of the energy budget.
\subsubsection{Energy budget analysis \label{sec:energy_budget_results}}
%- "sink and source"  umgewandelt in "stabilizing and destabilizing effect"
%- den numerischen Fehler rausgenommen (hab ich im Theorieteil auch gemacht, ich glaub da es klar ist dass du einen numerischen Fehler hast und dir schon vertraut wird dass du ihn richtig einordnest, muss man das nicht extra erwähnen.)

Here, we employ the energy budget introduced in Eq.~(\ref{eq:energy_budget}) to identify the physical mechanisms responsible for the stabilization or destabilization of the mode. To this end, the individual contributions to the growth rate are examined for both the two-dimensional and three-dimensional eddy viscosity fields at different deformation amplitudes. The objective is to gain insight into the mechanisms underlying the stabilization by the three-dimensional eddy viscosity observed in Sec.~\ref{sec:alpha_study} and, in particular, to shed light on why accounting for the three-dimensionality of the eddy viscosity is necessary to reach saturation.

The energy budget is evaluated for the leading stationary eigenmode at $\alpha=0$, at a moderate deformation of $\alpha=0.1$, and at the two saturation points $\alpha=0.17$ and $\alpha=-0.185$, where the growth rate obtained with 3D~$\nu_t$ reaches the corrected threshold $\sigma_0^\star$. Each case is evaluated with both 2D~$\nu_t$ and 3D~$\nu_t$. For $\alpha=0$, the two eddy viscosity fields coincide by construction, and this case therefore serves as a common reference.

\begin{figure}[t]
\centering
\def\svgwidth{1.0\columnwidth}
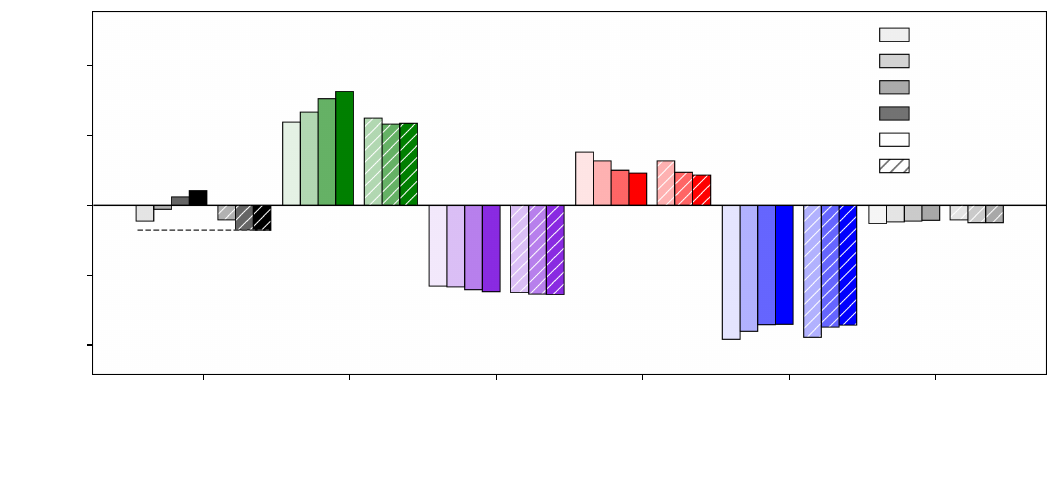
\caption{Terms of the energy budget, Eq.~(\ref{eq:energy_budget}), integrated over the full domain for the leading stationary eigenmode and expressed as contributions to the growth rate $\sigma\, (L_b/u_\infty)$. The bars within each term are always shown in the same order. Their shading indicates the base flow deformation $\alpha$. Plain bars denote cases computed with the 2D~$\nu_t$ and hatched bars cases with the 3D~$\nu_t$, as also marked by the brackets below each group. The brackets above the three dissipation groups indicate that the total dissipation is the sum of its two contributions. The dashed line in the growth rate group marks the corrected stability threshold $\sigma_0^\star$ (defined in Sec.~\ref{sec:alpha_study}).}
\label{fig:energy_budgets_bar_plot}
\end{figure}

Figure~\ref{fig:energy_budgets_bar_plot} shows the individual contributions to the growth rate integrated over the entire domain. The pressure and convection terms are omitted because their volume integrals vanish when the perturbations decay at the domain boundaries, as ensured here by the boundary treatment employing sponge layers. Production constitutes the dominant destabilizing contribution, whereas dissipation provides the dominant stabilizing contribution. The sponge term provides a small additional stabilizing effect. The decomposition of the dissipation term reveals that the contribution without the $\nu_t$ gradient stabilizes the mode, whereas the contribution arising solely from the eddy viscosity gradient is destabilizing. For $\alpha=0$, the latter reduces the stabilizing effect of the gradient-free dissipation contribution by approximately $40\%$. Neglecting the explicit contribution of the eddy viscosity gradient might therefore substantially overestimate the damping of the mode, highlighting the importance of accounting for spatial variations in the eddy viscosity. Nevertheless, the net contribution of eddy viscosity dissipation remains stabilizing in all cases considered. Production and net dissipation are of comparable magnitude, such that the growth rate is small relative to either contribution and is governed by the balance between them, together with the additional damping provided by the sponge term. The sponge term acts only in the vicinity of the outlet boundary, where it dissipates perturbation energy convected towards the outlet. Its position has negligible effects on the growth rate (see Appendix~\ref{apppendix:domain_length}).

\begin{figure}[t]
\centering
\def\svgwidth{0.9\columnwidth}
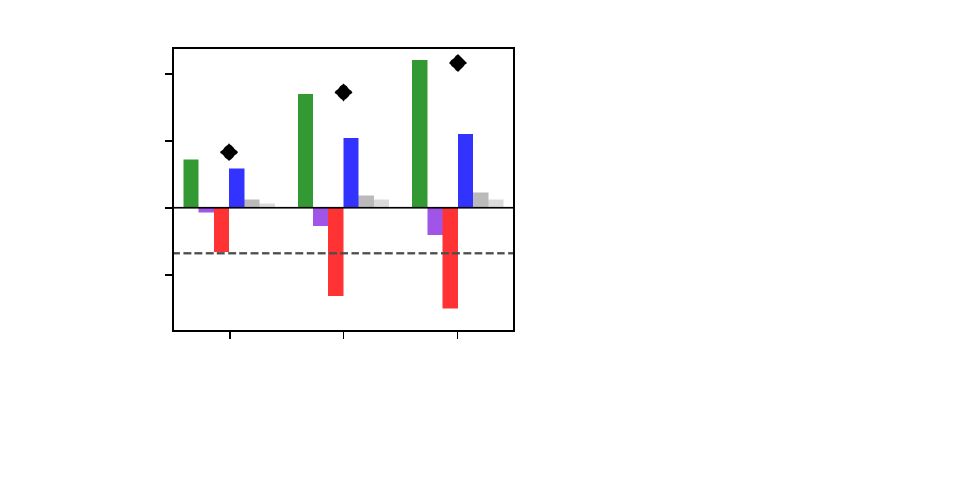
\caption{Absolute changes of the budget terms of Fig.~\ref{fig:energy_budgets_bar_plot} with respect to the spanwise-homogeneous base flow ($\alpha=0$), for the deformed base flows with (a) 2D~$\nu_t$ and (b) 3D~$\nu_t$. Each bar gives the value of an energy term of a deformed baseflow case ($\alpha\neq0$) minus its value at $\alpha=0$. The remainder contains the convection and pressure terms. Production, the two dissipation parts, the sponge term and the remainder add up to the change of the growth rate $\Delta\sigma$ (diamonds). The dashed line marks $\sigma_0^\star-\sigma_{\alpha=0}$, so a diamond on this line corresponds to a growth rate equal to the corrected stability threshold $\sigma_0^\star$.}
\label{fig:energy_budgets_diff_plot}
\end{figure}

% NEW DRAFT: 
Figures~\ref{fig:energy_budgets_diff_plot}(a) and (b) show how the individual budget terms change with the deformation amplitude relative to the reference case at $\alpha=0$. For each case, the bars add up to the change in growth rate, indicated by the diamonds. A negative bar indicates a change that stabilizes the mode, and a positive bar indicates a change that destabilizes it.

Figure~\ref{fig:energy_budgets_diff_plot}(a) shows the cases with 2D~$\nu_t$. The most visible change is the increase in production (green bars) with increasing deformation $|\alpha|$. The net dissipation (purple bars) becomes slightly more negative, so it stabilizes the mode more as the deformation grows. Its two contributions change in opposite directions: The gradient-free contribution (blue bars) increases and acts destabilizing, whereas the $\nabla\nu_t$ contribution (red bars) decreases and acts stabilizing. The change in the $\nabla\nu_t$ contribution is somewhat larger, which explains the small decrease in net dissipation. Since the eddy viscosity field is the same as at $\alpha=0$, these changes in dissipation result only from the change in the spatial structure of the eigenmode. Overall, the increase in production outweighs the small increase in dissipative stabilization, and the growth rate increases with $|\alpha|$.

Figure~\ref{fig:energy_budgets_diff_plot}(b) shows the cases with 3D~$\nu_t$. Here, the most important observation is that production changes only marginally with the deformation. The change in growth rate is therefore governed mainly by the dissipation. As with 2D~$\nu_t$, the gradient-free contribution (blue bars) increases and the $\nabla\nu_t$ contribution (red bars) decreases with increasing $|\alpha|$. However, their sum is more negative than with 2D~$\nu_t$, so the net dissipation stabilizes the mode more strongly and lowers the growth rate. The budget contributions at the two saturation points ($\alpha=-0.185$ and $0.17$) are nearly identical, which suggests that the same mechanisms limit the growth for both signs of the deformation.

In summary, the main difference between 2D and 3D~$\nu_t$ lies in the production. With 2D~$\nu_t$, production increases with the deformation and causes the growth rate to increase. With 3D~$\nu_t$, this increase does not occur, and the net dissipation is slightly more stabilizing. Within the limitations of the simplified mixing-length model, the three-dimensional eddy viscosity thus provides a possible mechanism for the finite-amplitude stabilization of the stationary mode.

\subsection{Tri-global resolvent analysis on the spanwise-homogeneous and the deformed base flow \label{sec:RA_results}}

%#KILIANS COMMENT FROM Nov9 # kann sein dass ich das so vorgeschlagen habe, aber es macht für mich gerade mehr sinn die RA erst einzuführen wenn du die ergebnisse zeigst. ist ja schon physikalisch ziemlich aners ob man sich den dynamik responce anschaut oder die stemtdynamik/stability. daher würde ich in chatpter E inen einleitenden satz schreiben der die RA motiviert, dann die gleichung schnell hinschreiben und direkt die ergebisse zeigen.

While the stability analysis describes the intrinsic dynamics of the linear operator, resolvent analysis describes how the flow responds to an external forcing \citep{FarrellIoannou1993, trefethen199, SchmidHenningson2001, McKeonSharma2010}. It accounts for non-modal amplification, is therefore suited to capture broadband dynamics, and has been used widely to identify the mechanisms behind coherent structures \citep{Illingworth_2018, Pickering_LiftUp2020, Schmidt2018JfM, MonsMarquet2024_DA, Mueller_2024JfM}. We use it to address two questions. First, we test whether the standing wave dynamics of the SPOD modes (Fig.~\ref{fig:SPOD}) are recovered in the tri-global resolvent analysis, in which the sidewalls are part of the linear operator. Second, the modal analysis in Sec.~\ref{sec:alpha_study} suggests two saturated states, described by positive and negative amplitudes of the stationary mode. If the flow saturates in one of the deformed states, this state could be regarded as a more suitable reference state for linearization, and the forced response about it might give a more realistic picture of the low-frequency dynamics. To test this, we perform the tri-global resolvent analysis on the spanwise-homogeneous base flow and on the deformed base flow at $\alpha=0.17$.

The resolvent formulation is obtained by adding a forcing term $\hat{\bm{f}}$ to the linearized equations Eq.~(\ref{eq:LSA_evp})
\begin{align}
(\bm{A}-i\omega \bm{B})\hat{\bm{q}} = \bm{D}\hat{\bm{f}} , \label{eq:RA_f}
\end{align}
with an input matrix $\bm{D}$ that allows the forcing to enter the momentum equations only. Written in input-output form, Eq.~(\ref{eq:RA_f}) becomes
\begin{equation}
    \hat{\bm{q}} = \bm{R}(\omega) \hat{\bm{f}} \ ,
\end{equation}
with the resolvent operator $\bm{R}=(\bm{A}-i\omega \bm{B})^{-1} \bm{D}$ that maps a forcing at frequency $\omega$ onto the corresponding response. A singular value decomposition $\bm{R} = \bm{U}\bm{\Sigma}\bm{V}^H$ at a given $\omega$ separates optimal forcing and response modes, collected in $\bm{V}$ and $\bm{U}$, while the singular values in $\bm{\Sigma}$ quantify the amplification of each pair. The response belonging to the leading singular value is the structure that the linear mechanisms of the flow amplify most.

% Resolvent Analysis originates from studies on stability and transition \citep{FarrellIoannou1993, trefethen199, SchmidHenningson2001} and was transferred to turbulent mean flows by \citet{McKeonSharma2010}. Since then, it has been used widely to identify the mechanisms behind coherent structures \citep{Illingworth_2018, Pickering_LiftUp2020, Schmidt2018JfM, MonsMarquet2024_DA, Mueller_2024JfM}. Adding a forcing term $\bm{\Hat{f}}$ to Eq.~(\ref{eq:LSA_evp}) gives
% \begin{align}
% (\bm{A}-i\omega \bm{B})\bm{\Hat{q}} = \bm{D}\bm{\Hat{f}} , \label{eq:RA_f}
% \end{align}
% with an input matrix $\bm{D}$ that allows the forcing to enter the momentum equations only. Written in input-output form, Eq.~(\ref{eq:RA_f}) becomes
% \begin{equation}
%     \hat{\bm{q}} = \bm{R}(\omega) \hat{\bm{f}} \ ,
% \end{equation}
% with the resolvent operator $\bm{R}=(\bm{A}-i\omega \bm{B})^{-1} \bm{D}$ that maps a forcing at frequency $\omega$ onto the corresponding response. A singular value decomposition $\bm{R} = \bm{U}\bm{\Sigma}\bm{V}^H$ at a given $\omega$ separates optimal forcing and response modes, collected in $\bm{V}$ and $\bm{U}$, while the singular values in $\bm{\Sigma}$ quantify the amplification of each pair. The response belonging to the leading singular value is the structure that the linear mechanisms of the flow amplify most. For the spatially uncorrelated true forcings, these leading responses coincide with the structures obtained from SPOD \citep{Towne2018}, which provides the basis for the comparison with the experimental data.

\begin{figure}[t]
\centering
\def\svgwidth{1.00\columnwidth}
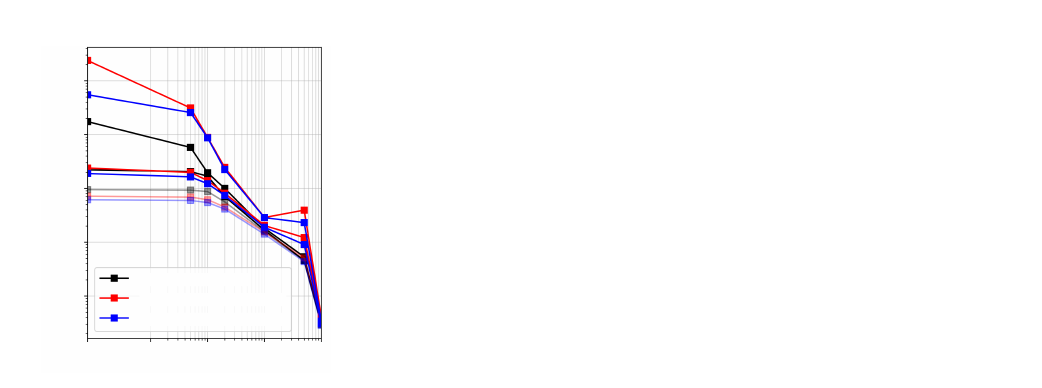
\caption{Tri-global resolvent analysis with the symmetric condition at the symmetry plane. (a) Normalized gain $\sigma^2 u_\infty^2/L_b^2$ over Strouhal number $\St$ for the spanwise-homogeneous base flow and for the deformed base flow at $\alpha=0.17$ with 2D~$\nu_t$ and with 3D~$\nu_t$. (b)--(d) Leading response mode of these three cases at $\St=1\times10^{-2}$. Panels (i), (ii) and (iii) show the real part, imaginary part and magnitude of the $u$ component in the horizontal plane, each normalized by its own maximum absolute value in that plane, and panels (iv) show isosurfaces of the real part at $\pm15\%$ of its maximum.}
\label{fig:RA_results}
\end{figure}

% RA RESULTS P2
Figure~\ref{fig:RA_results} shows the results for Strouhal numbers up to $\St=1$. Three cases are compared: the spanwise-homogeneous base flow, the deformed base flow at $\alpha=0.17$ with 2D~$\nu_t$, and the deformed base flow at $\alpha=0.17$ with 3D~$\nu_t$. As for the stability analysis, the problem is solved on one half of the channel. Since the leading eigenmode and the leading SPOD mode in the horizontal plane are both symmetric, only the symmetric solution is considered.

% RA RESULTS P3
The gain curves in Fig.~\ref{fig:RA_results}(a) attain their maximum at zero frequency and decay toward higher frequencies, similar to the characteristic low-pass filter response \citep{Plotkin1975, PoggieAIAA2015, MohammedTaifur_Weiss_2016, Cura2024, Bugeat2022JfM, FuchsJFM2026}. The largest gain at $\St=0$ is obtained with 2D~$\nu_t$, followed by 3D~$\nu_t$ and by the spanwise-homogeneous base flow. 
On the present mesh, the stationary eigenvalue obtained with 2D~$\nu_t$ at $\alpha=0.17$ lies above the neutral line (Fig.~\ref{fig:alpha_spectra}). The gain is still defined at real frequencies in this case, but it no longer describes the long-time response to sustained forcing as the eigenvalue is unstable. The case is nevertheless included at the same deformation to allow a direct comparison of the two eddy viscosity fields. The resolvent gain here is influenced by the distance of the eigenvalue to the neutral line ($\sigma=0$) which is shorter for the 2D~$\nu_t$ $\alpha=0.17$ case compared to the others. 
The case with 3D~$\nu_t$ yields a larger gain than the spanwise-homogeneous base flow, although its stationary eigenvalue lies further from the neutral line. Non-normality may play a role here: At $\alpha=0.17$, the subleading eigenvalue obtained with 3D~$\nu_t$ lies close to the leading one, and its eigenmode has a similar shape, since the two eigenvalues approach their collision (Fig.~\ref{fig:alpha_spectra}). Two closely spaced eigenvalues with nearly parallel eigenmodes make the operator strongly non-normal and can increase the gain beyond what the distance of the leading eigenvalue to the neutral line suggests \citep{Symon2018Non-normalityAnalysis}.

% RA RESULTS P4
Toward higher frequencies, the gain curves of the deformed cases approach each other. Both deformed cases show a second rise in gain around $\St=5\times10^{-1}$, which is associated with a shedding motion close to the sidewalls and is not pursued further here.

% RA RESULTS P5
Panels (b), (c) and (d) show the $u$ component of the leading response mode at $\St=1\times10^{-2}$ in the horizontal plane, with the (i) real part, (ii) imaginary part and (iii) magnitude, and as isosurfaces of the real part in (iv). For the spanwise-homogeneous base flow, panel (b), the response is nearly indistinguishable from the leading eigenmode in Fig.~\ref{fig:3D_LSA_results}. It consists of a central structure along the centerline, flanked by two nodes and by antinodes at the sidewalls. The real and the imaginary parts differ only in sign, so the nodes keep their spanwise position over the period and the response forms a standing wave. The magnitude in (iii) shows the same nodal structure. The forced response therefore carries the shape of the stationary eigenmode, which supports the interpretation that the low-pass filter behavior originates from this eigenmode. This response reproduces the standing wave pattern of the leading SPOD mode in the horizontal plane (Fig.~\ref{fig:SPOD}(d)), and it is obtained here from a linear operator in which the sidewalls are resolved explicitly, in agreement with our previous bi-global standing-wave modeling results~\citep{FuchsJFM2026}.

% RA RESULTS P6
On the deformed base flow, panels (c) and (d), the response is similar for both eddy viscosity fields but differs from the response on the spanwise-homogeneous base flow. The central structure flanked by two nodes is still visible in the real part. The imaginary part however shows that the nodes are located at different spanwise positions, so they move along the span over one period. The magnitude in (iii) confirms this, as it shows no clear nodal structure and a different spanwise distribution than in panel (b). The magnitude is larger toward the sidewalls than along the centerline. The response on the deformed base flow, therefore, does not recover the standing wave pattern of the leading SPOD mode, neither in its nodal structure nor in its magnitude distribution. Of the three cases, the spanwise-homogeneous base flow gives the best agreement with the experiment.

%======================================================================
\clearpage
\section{Discussion\label{sec:discussion}}
%======================================================================

% P1 Revisiting the two questions from the intro
The present study aims to bridge two interpretations of low-frequency breathing in TSBs. In the first, the breathing is the forced response of a weakly damped stationary mode. In the second, it results from bistable switching between two states. The discussion first considers whether the tri-global analysis, with the sidewalls resolved explicitly, recovers the previously observed standing-wave structure and how the channel width affects the mode selection. It then addresses the finite-amplitude behavior of the stationary mode, its relation to the shape of the 3D mean flow and to the experimentally observed bistable switching, and the choice of a suitable reference state for the linear description of the low-frequency dynamics.

% P2 tri-global recovers standing wave
To test the standing-wave model of \citet{FuchsJFM2026}, we resolved the sidewalls explicitly in the linear operator of the tri-global analysis and used a spanwise-homogeneous base flow. The three leading stationary eigenmodes (Fig.~\ref{fig:3D_LSA_results}) recover the node and antinode positions found in the bi-global analysis (Fig.~\ref{fig:biglobal_spectrum_LSA_SPOD}). Sorted by growth rate, their ordering matches both the ordering derived from the bi-global analysis, obtained from which spanwise wavenumbers satisfy the standing-wave boundary conditions, and the ordering of the three most energetic SPOD modes extracted from the horizontal-plane PIV data. The tri-global resolvent analysis supports these results: it retains the standing-wave structure of the leading SPOD mode (Fig.~\ref{fig:RA_results}). Using the spanwise-homogeneous base flow for resolvent analysis recovers the standing-wave dynamics without superposing traveling waves. This confirms a posteriori that the standing-wave pattern identified in \citet{FuchsJFM2026} is not an artifact of the bi-global superposition construction, but follows directly from the linear operator once the sidewalls are resolved explicitly.

% P3 domain width governs mode selection in our results
To assess whether the channel width governs the mode selection mechanism, we varied the spanwise domain width on the spanwise-homogeneous base flow. The results show that the channel width directly controls the number of spanwise nodes of the leading mode, confirming the hypothesis stated in \citet{FuchsJFM2026} that the sidewalls act as a wavenumber selector. The multiple spanwise nodes obtained for wider domains (Fig.~\ref{fig:L_study}) are reminiscent of the cellular patterns reported for stall cells and buffet cells \citep{WinkelmannBarlow1980_stallCells, SarrasJfM2024, Paladini2019, Plante2020SimilaritiesStall, Plante2020LinkDynamics}. In those studies the cells form on a nominally periodic or unbounded spanwise domain, whereas here the number of cells is set directly by the channel width, with the sidewalls reflecting the spanwise traveling waves. %The present setup uses slip sidewalls, so the reflection does not rely on the no-slip condition or on the sidewall boundary layers. We therefore expect that reflection is not restricted to solid walls, and that strong spanwise gradients in the mean flow could confine and reflect the waves in a similar way.
The present setup uses slip sidewalls, and with this condition, the tri-global analysis reproduces the standing waves of the SPOD modes. The bi-global standing-wave model of \citet{FuchsJFM2026} rests on the same assumption. The slip condition therefore appears to be a suitable sidewall condition for modeling the low-frequency dynamics. This suggests that the spanwise hydrodynamic waves, similar to acoustic waves in ducts, are well modeled by a wall condition that neglects viscous effects at the walls. We therefore expect that reflection is not restricted to solid walls, and that strong spanwise gradients in the mean flow could confine and reflect the waves in a similar way.

% P4: effect of sidewall confinement in the literature
The effect of sidewall confinement on flow separation has so far mainly been studied in shock buffet \citep{He2021, Lusher2025, Lusher2026, Sansica2023} and compression-corner SBLI flows \citep{Wang2015, Lusher2020, Liu2024}. Closest to the present configuration, \citet{He2021} performed a tri-global stability analysis of shock buffet on wings of finite aspect ratio with periodic spanwise boundary conditions, comparing spanwise-uniform and spanwise-nonuniform base flows on straight and swept wings, and found several zero-frequency modes that produce a spanwise-periodic shock distortion on the uniform base flow, developing into a spanwise cellular pattern once the base flow itself is three-dimensional. The growth rates of these modes were found to be sensitive to the aspect ratio and to the spanwise mesh spacing. The present results show the same sensitivity to the channel width (Fig.~\ref{fig:L_study}) and to the mesh resolution (Sec.~\ref{sec:mesh_Independence_and_growth_rate}).

% P4b: symmetric vs antisymmetric selection by confinement (moved from P4 and P11)
The channel width also determines whether the leading mode is symmetric or antisymmetric. That stronger confinement can turn the dominant structure from symmetric to antisymmetric has recently been observed experimentally for a Gaussian bump by \citet{Steacy_GaussianBump_2026_TSFP}, who found that with increasing confinement the low-frequency component is amplified and transitions to bimodal behavior with switching between antisymmetric states. On the same geometry, \citet{Manohar_GaussianBump_2026_JFM} describe the presence of two processes: a symmetric breathing-type modulation of the separated region and an antisymmetric very-low-frequency spanwise meandering of the separation zone. The presence of both motions can also be observed in our domain width study (Sec.~\ref{sec:domain_width_study}). Depending on the domain width, the antisymmetric mode, which breaks the spanwise symmetry and resembles a meandering of the bubble, coexists with the symmetric breathing mode, and for stronger confinement the antisymmetric mode becomes the leading one (Fig.~\ref{fig:L_study}). %These studies describe the symmetry-breaking antisymmetric mode as the dominant one, which is not the case in our configuration. In the picture of our domain width study, this might still be the same mechanism, since in a narrower domain the symmetry-breaking mode would become dominant.

% P5: intro to second question: why we believe the modes are unstable and how we construct the deformed flow
The following part of the discussion concerns the role of the stationary mode in deforming the flow and its possible connection to bistable switching. As shown in Sec.~\ref{sec:mesh_Independence_and_growth_rate}, two factors suggest that the growth rate obtained here underestimates the physical one: finer meshes yield larger growth rates and the reverse flow of the present base flow is underpredicted. We therefore expect the stationary mode to be unstable in the physical flow, which is consistent with the unstable stationary mode of the bi-global analysis with the unscaled eddy viscosity in \citet{FuchsJFM2026} and with the positive growth rate of the stochastic model by \citet{SteinfurthPRF2026}. Based on the mesh independence study, we extrapolate a growth rate for an infinitely fine mesh, which is then used to estimate a corrected stability threshold. Building on this assumption of an unstable stationary mode, we superpose the scaled leading eigenmode onto the spanwise-homogeneous base flow to deform the flow, and then conduct the modal analysis again on this deformed base flow.

% P6: 3D mode superposition in the literature
The idea of imprinting a three-dimensional mode onto a two-dimensional base flow has also been explored by other researchers in the context of separation bubbles. \citet{Rodriguez2011} linearly superposed the leading stationary three-dimensional global eigenmode onto the two-dimensional base flow of a stalled airfoil and showed that the resulting surface-streamline topology is strongly reminiscent of the stall cells observed experimentally. \citet{Sidharth2018} investigated hypersonic double-wedge compression-corner flow with bi-global stability analysis, performed the same reconstruction, and showed that superposing the leading stationary eigenmode on the two-dimensional base flow organizes the recirculation bubble into three-dimensional cells. In both studies, the superposition served to visualize the topology imposed by the mode, whereas here the deformed base flow is itself used for a new stability analysis, which provides a simple quasi-nonlinear model of how the mode changes with its own amplitude.

% P7: our results show saturation in both directions, similarities with 3D mean and with the two bistable states
The results show that deformations in both directions (contraction or expansion of the bubble along the centerline) lead to a saturated state at a certain deformation amplitude ($\alpha\approx0.17$ and $\alpha\approx-0.185$). Imprinting the stationary eigenmode of the saturated state on the spanwise-homogeneous base flow and scaling it with a large amplitude recovers a flow that shares strong qualitative similarities with the 3D mean flow (Fig.~\ref{fig:deformed_mode_shapes_compared_with_PINN}). More importantly, the two states have the same topological appearance as the two bistable states shown experimentally by \citet{SteinfurthPRF2026}. In their Langevin model, the state of zero amplitude is unstable and turbulent forcing drives switching between two equilibria. In the present model, the spanwise-homogeneous base flow takes the role of this unstable equilibrium and the two deformed base flows take the role of the saturated states. Similar dynamics have been described for other turbulent flows in which an instability generates a large-scale field over a turbulent background, namely the von K\'arm\'an sodium dynamo experiment, a quasi-two-dimensional Kolmogorov flow and turbulent Rayleigh--B\'enard convection \citep{Gallet_bistability_2012}. In those flows, long residence times in one state alternate with short transitions to another, and the symmetry broken by each state is recovered only in the long-time average. If the two states are visited with unequal residence probabilities, possibly because of imperfect experimental boundary conditions, their average could contribute to the spanwise deformation of the 3D mean flow.

% P8: saturation depends on 3D nut
Turbulence modeling governs whether this growth saturates. With the 2D eddy viscosity, the growth rate keeps increasing with the deformation. With the 3D eddy viscosity, it decreases and reaches the corrected stability threshold for both signs of the deformation (Fig.~\ref{fig:alpha_spectra}). In all cases, the eddy-viscosity gradient term in the energy budget has a destabilizing effect on the growth rate. A similar effect has been reported for a turbulent swirling jet by \citet{EunokYim_2026_gradient_nut} and for a TSB over a smooth bump by \citet{Klopsch2026_TSFP}. The large difference between the 2D and 3D eddy viscosity, however, results mainly from production, which does not increase with the deformation when the 3D eddy viscosity is used (Sec.~\ref{sec:energy_budget_results}).

% hypothesis why production is increased with 2D nut
Production depends on the base flow and on the mode [Eq.~(\ref{eq:energy_budget})]. Since the base flow is identical for 2D and 3D~$\nu_t$, a difference in production can only result from a different mode shape. A possible explanation is the following. With 2D~$\nu_t$, the eddy viscosity does not adapt to the shear layer moved by the deformation, so the mode can concentrate in regions of strong shear without additional dissipation and gains production. With 3D~$\nu_t$, the mixing-length model increases the eddy viscosity where $\partial \bar{u}_\alpha/\partial y$ increases. Concentrating in these regions would now cost dissipation, so the mode shifts toward regions of weaker shear, which lowers production. The main effect of 3D~$\nu_t$ is thus a change of the mode shape. It increases the net dissipation only moderately, but it prevents the mode from extracting energy where the shear is strong and the eddy viscosity is low.

A three-dimensional eddy viscosity therefore appears to be crucial to capture the modal dynamics of a deformed base flow. A sensitivity of stationary modes to the turbulence closure was reported by \citet{SarrasJfM2024}, where modes that are unstable with a frozen eddy viscosity become stable once the eddy-viscosity perturbation is retained. There, however, the eddy viscosity responds to the linear perturbation, whereas here it responds to the deformation of the base flow. This result carries uncertainties, since 3D~$\nu_t$ relies on a local mixing length evaluated on the spanwise-homogeneous base flow, whose accuracy is expected to degrade as the deformation grows. We nevertheless retain this simple model, since it reproduces the features observed experimentally.

% P9: eigenvalue collision in the literature
For larger deformations, the leading stationary eigenvalue merges with a subleading one at an exceptional point and turns into a complex-conjugate pair (Figs.~\ref{fig:alpha_spectra} and \ref{fig:zero_eigenvalue_collision}). This resembles the bifurcation sequence reported for the low-frequency stall mode of airfoils, in which oscillatory and stationary eigenvalues are connected through two-fold degenerate eigenvalues \citep{Busquet_Marquet_JfM_2021, SarrasPhD_thesis}, and raises the possibility that the deformation provides a route from a stationary to a low-frequency oscillatory instability. A stationary mode that becomes oscillatory has also been reported for buffet and stall cells on swept wings \citep{Paladini2019, Plante2020LinkDynamics}, but there the frequency is linked to the spanwise convection of the cells with increasing sweep, which is absent in the present configuration.

% P10: RA on deformed does not work
Using the deformed state for the tri-global resolvent analysis shows that the characteristic low-frequency breathing mode that was found in the SPOD in \citet{FuchsJFM2026} is not retained. Using the spanwise-homogeneous base flow, however, shows a very good match with the experimental SPOD modes. A possible explanation is that a saturated state, which the flow visits only intermittently, is not a suitable equilibrium for the linearization, while the spanwise-homogeneous base flow lies between the two states. The SPOD uses a Fourier ansatz to decompose the data and therefore represents the switching as low-frequency harmonic content, even if the underlying dynamics is not harmonic. That the spanwise-homogeneous base flow is a more suitable base state than a deformed state is therefore plausible when the data are interpreted as bistable switching. 

% P11: NEW discussion of the two explanations of TSB dynamics
The earlier analysis in \citet{FuchsJFM2026} identified the spatial structure and the linear amplification mechanism of the breathing. The bi-global stability analysis already yielded an unstable leading stationary mode. The eddy viscosity was then scaled to obtain a stable spectrum, which allowed a standard resolvent analysis, and the scaling factor was chosen to reproduce the measured cutoff frequency of the low-pass filter behavior. Based on this stable spectrum, the dynamics were interpreted as the response of a weakly damped, stochastically forced stationary mode. The present results add a complementary view on the low-frequency breathing, which explains it as switching between two bistable states, as recently experimentally observed by \citet{SteinfurthPRF2026} and consistent with the bistability observed in comparable configurations \citep{Manohar_GaussianBump_2026_JFM, WilliamsSmits_asymmetry_review_2025}. In our interpretation, an initially unstable stationary mode grows and eventually saturates, which is possible in two directions. In one state, the separation bubble is larger near the sidewalls and smaller along the centerline. In the other state, it is larger along the centerline and smaller near the sidewalls. The three-dimensional deformation of the base flow and the associated redistribution of the eddy viscosity provide a possible mechanism for this finite-amplitude stabilization, while turbulent forcing drives intermittent switching between the preferred states. Depending on the confinement, the mode is either symmetric or antisymmetric (compare \citet{Steacy_GaussianBump_2026_TSFP} and Fig.~\ref{fig:L_study}). The two perspectives explaining the low-frequency breathing are not incompatible and ultimately depend on whether the zero-frequency mode is stable or unstable. Both mechanisms could even coexist with one switching bistable mode and additional  weakly stable modes at other spanwise wavenumbers that are forced by background turbulence. 

% P12: model uncertainty
The absolute value of the growth rate, and hence the saturation amplitudes estimated here, are subject to four main model uncertainties. First, the growth rates could not be fully converged with the available computational resources, because the present solver does not support multi-node parallelization (such as MPI). The corrected stability threshold relies on an extrapolation of the mesh study (Sec.~\ref{sec:mesh_Independence_and_growth_rate}), which assumes that the discretization error depends only weakly on the deformation. Second, the eddy viscosity is frozen in the linear operator. The effect of retaining its perturbation remains unclear for the present configuration, although \citet{SarrasJfM2024} found that it stabilizes stationary modes in their stall-cell study. Third, the RANS base flow likely underpredicts the reverse flow, and the growth rate of the stationary mode has been linked to the reverse-flow strength \citep{Rodrguez2010, SavarinoJFM2025, Scholten2026}. Fourth, the three-dimensional eddy viscosity is based on a simplified mixing-length model evaluated on the spanwise-homogeneous base flow, whose accuracy is expected to degrade for larger deformations. Assimilating the RANS solution to the measured mean flow and including a linearized eddy-viscosity model \citep{SarrasJfM2024}, as suggested in \citet{FuchsJFM2026}, would reduce the second and third uncertainties.

%======================================================================
\section{Conclusion\label{sec:conclusion}}
%======================================================================

% P1: setup (unchanged)
Three-dimensional, spanwise structured stationary eigenmodes are a feature of laminar and turbulent separation bubbles across many different flow configurations. In our previous work \citep{FuchsJFM2026}, sidewall confinement was modeled by superposing traveling waves into standing waves. The present work extends this bi-global setup to a tri-global one, in which the slip sidewalls are modeled explicitly.
The modeling setup is used to validate our previous analysis and investigate the effect of the spanwise domain extent. Ultimately, we employ this framework to establish a link between three characteristic features of turbulent separation bubbles: low-frequency breathing, bistable switching, and the characteristic three-dimensional mean flow shape.

% P2: short summary of the methods
We performed tri-global stability and resolvent analyses of the separation bubble over a backward-facing ramp, first on a 2D RANS solution that was extruded in the spanwise direction to create a spanwise-homogeneous base flow for the experimental and for varied channel widths, and then on deformed base flows obtained by superposing the scaled leading stationary eigenmode. The deformed base flows were combined either with the spanwise-homogeneous eddy viscosity of the RANS solution or with a three-dimensional eddy viscosity from a mixing-length model. An energy budget of the leading eigenmode was used to identify the terms that most contribute to its growth rate. From these analyses, we draw the following main conclusions.

% 1)
The bi-global ansatz and the standing-wave model of \citet{FuchsJFM2026} are confirmed, and the sidewalls are indeed reflective. With the sidewalls resolved in the linear operator, the leading stationary eigenmodes and the resolvent response on the spanwise-homogeneous base flow reproduce the standing waves of the measured SPOD. This implies that large-scale hydrodynamic structures can reflect off solid walls, much like acoustic fluctuations. It is found that the channel width sets the number of spanwise nodes of the leading mode and decides whether the symmetric or the antisymmetric solution leads.

% 2)
The stability analysis suggests that the characteristic 3D mean flow shape is likely formed by an unstable global mode. The mesh study indicates that the leading stationary mode is weakly unstable. 
When this unstable eigenmode deforms the base flow, the state at which the growth rate saturates has a bubble that is small along the centerline and large toward the sidewalls, which is the main topological feature of the 3D mean flow. The large reverse-flow regions near the sidewalls may therefore not be caused by corner effects alone.

% 3)
From a stability analysis perspective, the characteristic breathing dynamics can arise from the forced response of a stable mode. Our finite-amplitude analysis shows that these dynamics can also be well modeled as bistable switching. The growth rate of the leading mode saturates for both signs of the deformation, which yields two preferred states with a contracted or an enlarged bubble along the centerline. These states resemble the bistable states identified experimentally by \citet{SteinfurthPRF2026}, with the spanwise-homogeneous base flow taking the role of the unstable equilibrium. Resolvent analysis on the spanwise-homogeneous base flow reproduces the SPOD modes, whereas the response on the deformed base flow does not. This suggests that a saturated state, which the flow visits only intermittently, is not a suitable reference state for the linearization.

% 4)
An in-depth analysis of the energy budget of the global mode highlights that turbulence modeling is important and could play an important role in saturation. With the spanwise-homogeneous eddy viscosity, the growth rate keeps increasing with the deformation. With the three-dimensional eddy viscosity, production remains constant while dissipation increases, so the growth rate reaches the corrected stability threshold at a finite deformation of either sign. %The term containing the eddy-viscosity gradient reduces the damping of the mode by about $40\%$ on the spanwise homogeneous base flow, so the spatial variation of the eddy viscosity cannot be neglected.

% P_last: In summary
In summary, the earlier analysis \citep{FuchsJFM2026} identified the spatial structure and the linear amplification mechanism of the breathing and interpreted it as a weakly damped, stochastically forced stationary mode. The present results extend this picture toward a nonlinear interpretation in which an initially unstable global mode leads to bistable flow dynamics. The 3D deformation of the base flow and the associated redistribution of the eddy viscosity provide a possible mechanism for finite-amplitude stabilization, while turbulent forcing drives intermittent switching between the preferred states. Both views are compatible, and which one applies depends on whether the stationary mode is stable or unstable. %The conditions that decide this remain an open question for future work.

\begin{acknowledgments}

The authors gratefully acknowledge funding by the Deutsche Forschungsgemeinschaft (DFG, German Research Foundation) Project numbers 504349109, 506170981.\\

The authors gratefully acknowledge the computing time made available to them on the high-performance computer Lise (CLX large and huge nodes) at the Conrad Zuse Institut Berlin (ZIB). This center is jointly supported by the Federal Ministry of Research, Technology and Space and the state governments participating in the National High-Performance Computing (NHR) joint funding program (https://go-nhr.de/our-partners).\\

We thank Ben Steinfurth for providing the experimental data set and for his previous work, on which the present study builds. We thank Julien Weiss for the fruitful discussions. The authors thank Thomas Kaiser and Philipp Ziffer for their input on the numerical implementation of the tri-global stability analysis in FELiCS.\\

\section*{Declaration of AI use}
The authors hereby acknowledge that the use of AI tools (Anthropic Claude Code with Claude Opus 5, 5.5 and Fable 5) has been made to revise the text for conciseness, readability, spelling, grammar, and clarity. They have been used for literature search assistance and for code generation of data pre- and postprocessing scripts. DeepL has been used for the translation of text drafts and for language refinement. AI-assisted coding followed author prescribed guidelines. All facts and citations suggested by generative models were verified to prevent hallucinations.
\section*{Data availability}
The linear stability and resolvent analyses in this article were performed with the solver FELiCS, which is open source and publicly available~\cite{FELiCS_JOSS}. The base flows and computational meshes that support the findings of this article are available from the authors upon reasonable request.
% \section*{Declaration of Interests}
% The authors report no conflict of interest.
\end{acknowledgments}

%======================================================================
\clearpage
\appendix
%======================================================================

\section{Influence of the streamwise domain length on the leading eigenvalue}\label{apppendix:domain_length}

The leading eigenmode forms a streamwise elongated structure that persists far downstream of reattachment and decays only slowly, as discussed in Sec.~\ref{sec:numerical_setup}. Since every additional streamwise length enters the cell count in all three directions, the domain of the tri-global analysis is truncated more aggressively than in the bi-global setup and the decay of the mode is enforced by the sponge region. Both measures may affect the solution, and it therefore has to be verified that the leading eigenvalue is not a result of the chosen domain length and the associated sponge position. This is assessed here in two ways, first by the growth rate itself and second by the streamwise distribution of the energy budget terms.

\begin{figure}[b]
\centering
\def\svgwidth{0.5\columnwidth}
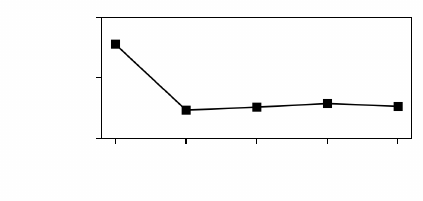
\caption{Normalized growth rate $\sigma L_b/u_\infty$ of the leading eigenvalue of the tri-global stability analysis on the spanwise-homogeneous base flow as a function of the streamwise domain length modulation $\Delta L_x/L_b$, relative to the reference domain length $L_x=1.5\,\mathrm{m}$ ($7.5L_b$) used throughout this work. Positive values of $\Delta L_x$ denote a longer domain. The sponge region is shifted with the domain outlet, so that the undamped region always ends $0.5\,\mathrm{m}$ ($2.5L_b$) upstream of the outlet plane.}
\label{fig:domain_length_study}
\end{figure}

Figure~\ref{fig:domain_length_study} shows the growth rate of the leading eigenvalue of the tri-global stability analysis on the spanwise-homogeneous mean field, computed on one half of the channel with symmetric boundary conditions at the symmetry plane (Table~\ref{tab:BCs}). The streamwise domain length is varied from $1L_b$ longer to $3L_b$ shorter than the reference length of  $1.5\,\mathrm{m}$ ($7.5L_b$). The undamped region of the sponge, introduced in Sec.~\ref{sec:numerical_setup}, ends $0.5\,\mathrm{m}$ ($2.5 L_b$) upstream of the outlet plane. When the domain length is changed, the sponge is shifted accordingly so that this distance to the outlet remains fixed. For domains shorter than the reference length, the growth rate is larger than the reference value. Truncating the domain before the structure has sufficiently decayed affects the growth rate. The reference domain length yields a converged growth rate, and extending the domain further leaves the growth rate unchanged. The streamwise extent of the reference domain is therefore sufficient for the growth rate to be independent of the domain length.

\begin{figure}[bht]
% \centering
% \includegraphics[width=0.65\columnwidth]{img/appendix/energy_budget_comparison_line_x.png}
\def\svgwidth{0.70\columnwidth}
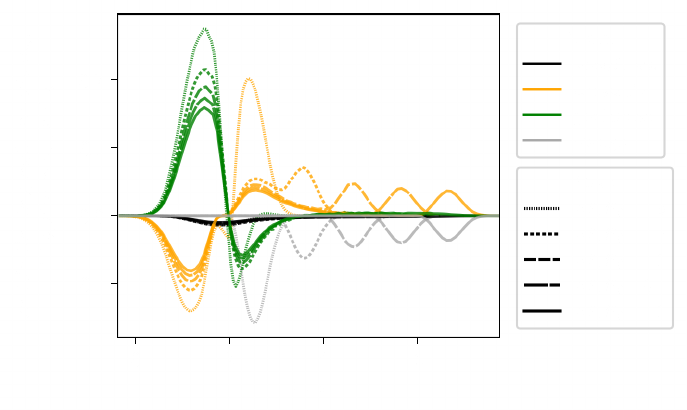
\caption{Growth rate, convection term, production term and sponge term of the energy budget in Eq.~\eqref{eq:energy_budget} for the leading eigenmode of the tri-global stability analysis on the spanwise-homogeneous base flow. The terms are normalized as contributions to the growth rate $\sigma L_b/u_\infty$, integrated over $y$ and $z$ and shown as functions of the streamwise coordinate $x/L_b$. The domain length is changed by $\Delta L_x/L_b=-3$ to $+1$ with respect to the reference domain ($\Delta L_x=0$). The sponge region is shifted with the domain outlet, so that its distance to the outlet plane remains fixed at $0.5\,\mathrm{m}$ ($2.5 L_b$).}
\label{fig:domain_length_study_energy_terms}
\end{figure}

Figure~\ref{fig:domain_length_study_energy_terms} complements this result with selected terms of the energy budget shown in Sec.~\ref{sec:energy_budget_results}, shown as a function of the streamwise coordinate for the same set of domain lengths. Shortening the domain moves the sponge upstream and thereby closer to the core of the mode near the separation bubble, where the mode has the largest magnitude. Selected terms are examined: the budget sum, the convection term, the sponge term and the production term. The budget sum is labeled as growth rate in Fig.~\ref{fig:domain_length_study_energy_terms}, since its integral over $x$ equals $\sigma$. This representation localizes the effect of the truncation, which the growth rate alone summarizes in a single value.

For $\Delta L_x/L_b=-3$ all four terms change considerably. The sponge reaches into the region in which the mode returns energy to the mean field (negative production), and the negative production peak is shifted upstream, while the positive production peak further upstream, where the mode receives energy from the mean field, is about 50\% larger than in the cases with $\Delta L_x/L_b\geq-1$. The convection term changes as well, with a much stronger negative peak upstream and a large positive peak inside the sponge region. The domain truncation therefore has a strong influence on the energy balance itself and not only on the decay of the structure downstream of it. For $\Delta L_x/L_b=-2$ the growth rate is already close to the reference value in Fig.~\ref{fig:domain_length_study}, but the energy terms still deviate noticeably, so that the growth rate alone does not indicate a sufficient domain length. For $\Delta L_x/L_b\geq-1$ the production, convection and budget sum curves collapse onto each other. The reference domain length ($\Delta L_x=0$) thus keeps the sponge sufficiently far away from the region in which the mode is sustained and is an appropriate choice.

% \section{Slip vs no-slip sidewalls \label{app:noslip}}
% \begin{figure}[t]
% \centering
% \includegraphics[width=0.5\columnwidth]{img/appendix/noslip_vs_slip_draft1.PNG}\caption{Tri-global LSA with spanwise homogenous mean field. Leading mode comparison of real of u-component using slip side walls and no slip sidewalls \lf{THIS IS JUST A SCREENSHOT FROM THE VIGO PRESENTATION. I will redo it with the current visualization settings}}
% \label{fig:slip_vs_noslip}
% \end{figure}
% Slip or no-slip LSA does not matter much; the central structure has a similar size. \lf{Do we want to keep this here? If yes I will update the plot and write a little more here.}

\section{Mixing length field}\label{sec:appendix_mixing_length}
\begin{figure}[b]
\centering
\def\svgwidth{0.7\columnwidth}
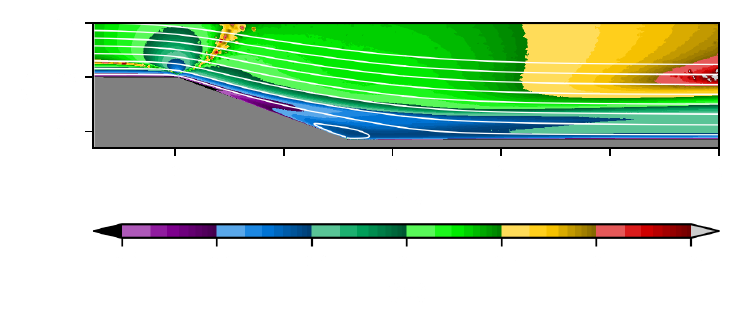
\caption{Squared mixing length $l_m^2$, normalized by $L_b^2$, computed with Eq.~\eqref{eq:mixing_length} from the eddy viscosity $\nu_t$ of the 2D RANS solution and the local shear rate $|\partial\bar{u}/\partial y|$. White lines show streamlines of the 2D RANS solution.}
\label{fig:mixing_length}
\end{figure}

Figure~\ref{fig:mixing_length} shows the mixing length used to create the 3D eddy viscosity field. 

\section{\label{sec:zero_eigenvalue_collision}Collision of stationary eigenvalues of the deformed base flow}

\begin{figure}[t]
\centering
\def\svgwidth{0.6\columnwidth}
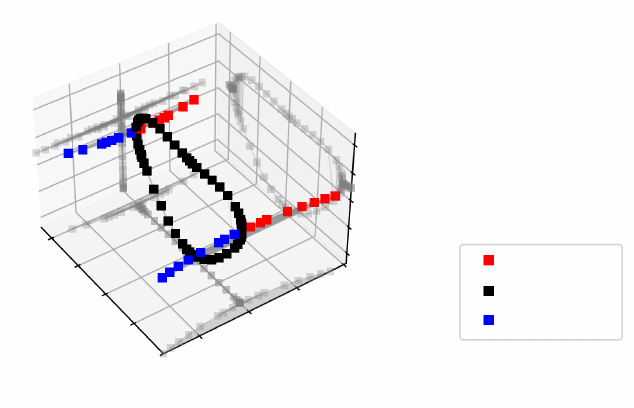
\caption{\label{fig:zero_eigenvalue_collision}Eigenvalues of the tri-global stability analysis on the deformed base flow with the three-dimensional eddy viscosity 3D~$\nu_t$, also shown in Fig.~\ref{fig:alpha_spectra}(a), plotted over the Strouhal number $\St$, the normalized growth rate $\sigma L_b/u_\infty$ and the base flow deformation $\alpha$. Black markers denote stationary eigenvalues with $|\St|\le10^{-5}$, and red and blue markers denote eigenvalues with $\St>10^{-5}$ and $\St<-10^{-5}$. Gray markers show the projections of the eigenvalues onto the $\alpha$--$\St$, $\alpha$--$\sigma$ and $\St$--$\sigma$ planes.}
\end{figure}

Figure~\ref{fig:zero_eigenvalue_collision} shows the eigenvalues obtained on the deformed base flow with the three-dimensional eddy viscosity 3D~$\nu_t$, also shown in Fig.~\ref{fig:alpha_spectra}(a), as a function of the deformation $\alpha$. As $|\alpha|$ increases, the growth rate of the leading stationary eigenvalue decreases and that of the subleading stationary eigenvalue increases. At $\alpha\approx0.173$ and $\alpha\approx-0.186$, the two eigenvalues merge and their eigenmodes become identical. For larger $|\alpha|$, they leave the real axis as a complex-conjugate pair with small frequencies of opposite sign. A merging of both eigenvalues and eigenmodes is characteristic of an exceptional point \cite{Heiss_2004_exceptional_point, Mensah_2018_exceptional_point, Orchini_2020_JFM}. At such a point, the eigenvalues are highly sensitive to small changes of the base flow \cite{Mensah_2018_exceptional_point, Orchini_2020_JFM}. If eigenvalues above the corrected threshold $\sigma_0^\star$ are regarded as unstable, the leading stationary eigenvalue becomes neutral at $\alpha\approx0.17$ and $\alpha\approx-0.185$, shortly before the collision. The leading mode is therefore still stationary at the estimated saturation points, and the exceptional point approximately marks the point at which a stationary and an oscillatory eigenvalue meet near the corrected threshold $\sigma_0^\star$. With the spanwise-homogeneous eddy viscosity 2D~$\nu_t$, no collision occurs in the considered range of $\alpha$.

A similar organization was reported by \citet{Busquet_Marquet_JfM_2021} for the low-frequency stall mode of an airfoil. Along the branches of steady RANS solutions, this mode undergoes two Hopf bifurcations and two saddle-node bifurcations, and it passes through two points with a two-fold degenerate eigenvalue, where it changes between oscillatory and stationary behavior \citep[see also][]{SarrasPhD_thesis}. In that study, the control parameter is the angle of attack and the base flows are steady RANS solutions. Here, the control parameter is the imposed deformation, and the deformed base flows are not RANS solutions, so the similarity is only qualitative. A stationary leading mode that becomes oscillatory has also been reported for buffet and stall cells on swept wings \citep{Paladini2019, Plante2020LinkDynamics}. There, however, the frequency increases with the sweep angle and is linked to the spanwise convection of the cells, a mechanism that is absent in the present unswept configuration.

% ============================================================
% Bibliography
% ============================================================
% \clearpage
\bibliography{references_manual_2026_12_11_v3}% Produces the bibliography via BibTeX.

\end{document}